\documentclass[english,12pt,aps,pre,a4paper,preprintnumbers,floatfix,nofootinbib,showpacs,superscriptaddress,notitlepage]{revtex4-1}

\usepackage{booktabs}
\usepackage{amsmath}
\usepackage{graphicx} 
\pdfoutput=1
\usepackage[caption=false]{subfig}
\usepackage{graphicx}
\usepackage{rotate}
\usepackage[utf8]{inputenc}
\usepackage{bbold}
\usepackage{amsmath}
\usepackage{amssymb}
\usepackage{float}
\usepackage{comment}
\usepackage{soul}
\usepackage{lineno}
\usepackage[usenames,dvipsnames]{color}
\usepackage[colorinlistoftodos]{todonotes}
\usepackage[colorlinks=true,citecolor=blue,urlcolor=blue, linkcolor=blue]{hyperref}
\usepackage[normalem]{ulem}
\usepackage{tikz}
\usepackage{pythonhighlight}
\newcommand {\ignore}[1]{}
\usepackage{multirow}
\usepackage{comment}
\definecolor{darkred}{rgb}{0.6,0,0}

\usepackage[english]{babel}
\usepackage{blindtext}
\definecolor{midnightblue}{RGB}{25,25,112}
\definecolor{brown}{rgb}{0.59, 0.29, 0.0}

\newcommand{\AddrIISERchem}{Department of Chemistry, Indian Institute of \\ Science Education and Research Bhopal, Bhopal, 462066, India}

\newcommand{\AddrIISERphy}{Department of Physics, Indian Institute of \\ Science Education and Research Bhopal, Bhopal, 462066, India}

\newcommand{\AddrIITHphy}{Department of Physics, Indian Institute of Technology Hyderabad, \\ Kandi-502284, Sangareddy
Telangana, India}

\begin{document}

\title{Stochastic thermodynamics of a particle in Burgers' flow} 

\author{Yasheel Sharma}\thanks{Equal contribution} 
\affiliation{\AddrIISERphy} 
\author{Debasish Saha}\thanks{Equal contribution} 
\affiliation{\AddrIISERphy} 
\author{Anupam Gupta} 
\affiliation{\AddrIITHphy} 
\author{Rati Sharma}\email{rati@iiserb.ac.in} 
\affiliation{\AddrIISERchem} 
\begin{abstract} 
\vspace{1cm} 
The medium that a mesoscopic particle like a colloid is immersed in strongly influences its dynamics and energetic interactions. Although the thermodynamics of mesoscopic particles in steady flows is well-studied, the understanding in the presence of time-dependent flows is lacking. Therefore, in this study we consider a harmonically trapped colloidal particle experiencing thermal fluctuations while being advected by a time-dependent, specifically, Burgers' flow field. We analyze this system in the low Reynolds number regime, thereby eliminating shocks by construction, while still accessing a transient flow field that peaks and eventually diminishes.  We find that at short times, the flow pulse overcomes the trapping potential and drives the particle away, leaving the long-time dynamics governed by the trap and noise. Examining the thermodynamics, trajectory-level accumulated work and heat fluctuate with the particle's position. While the mean work stays strictly positive and increases monotonically over time, a fraction of trajectories exhibit negative work, reflecting energy uptake from the surroundings; this negative-work fraction shrinks over time, consistent with the thermodynamic fluctuation theorem. Similarly, time-dependent heat exchange starts negative at short times- as the system draws heat from the bath to drive the transition with negligible intrinsic energy- before becoming positive at long times once the system accumulates enough energy to sustain the process and release heat to the surroundings. Overall then, this study looks at the interplay between two opposing forces that drive the dynamics and the thermodynamics of the system.

\end{abstract}
\maketitle
\section{Introduction} 
\label{sec:introduction} 

Thermal fluctuations at mesoscopic scales are comparable to the energy scales governing a system, making macroscopic quantities such as work, heat, and entropy inherently stochastic. Colloidal particles provide a particularly useful setting for studying these fluctuations. Their dynamics can be experimentally controlled and resolved at the single-particle level, while their stochastic energetics can be described within the framework of stochastic thermodynamics \cite{sekimoto1998langevin, speck2008role, seifert2012}. This makes colloidal systems useful both for studying nonequilibrium thermodynamic principles theoretically \cite{mazonka1999exactly, farago2002injected, van2003stationary, van2003extension, taniguchi2007onsager, minh2009path, saha2009entropy, seifert2012, sharma2012force, semeraro2023} and experimentally \cite{wang2002experimental, trepagnier2004experimental, wang2005, khan2011irreversibility}, and for providing simple realizations of more complex mesoscopic dynamics. For example, DNA-linked colloidal chains have been used as models of semiflexible polymers, reproducing their bending and relaxation dynamics \cite{li2010bending}, while dense colloidal suspensions provide model systems for studying structural relaxation and dynamical heterogeneity in glasses \cite{fris2011experimental}. Interacting colloids have also been used to study collective behaviour in crystals, glasses, and gels \cite{lu2013colloidal}. Similarly, colloidal probe particles have been used to study thermal fluctuations and response in ageing viscoelastic materials \cite{jop2009experimental}. 

A typical experimental or computational framework involves driving an initially equilibrated system out of equilibrium in a well-defined manner. A well-established approach is to manipulate the external potential acting on the particle. Experiments with optical traps, for example, have investigated protocols involving translation of the trap centre \cite{ashkin1986, wang2002experimental, wang2005} and modulation of the trapping potential \cite{carberry2004fluctuations, blickle2006}. Similar ideas have been explored using magnetic \cite{jayannavar2007charged, saha2008nonequilibrium} and electric fields \cite{jimenez2009fluctuation, jimenez2010work, jimenez2010entropy}, allowing the potential landscape and associated forces to be varied externally. An alternative route to nonequilibrium driving is provided by hydrodynamic flow. Stochastic thermodynamics in such flow-driven systems has been investigated for a range of elementary cases, including shear flows \cite{gerloff2018stochastic, si2020self}, elongational \cite{sharma2011, saha2024work}, linear mixed flows \cite{pagare2019stochastic} and gradient flows \cite{vucelja2015extreme}. 

In contrast to these steady flow settings, time-dependent flows are more representative of real-world physical systems such as microfluidics \cite{squires2005microfluidics, isa2009velocity, nikoubashman2013computer, howard2015inertial}, where external control and channel geometry routinely produce time-dependent flow fields, polymer processing \cite{bird1987dynamics}, where start-up, cessation, and oscillatory flows dominate industrial operations, and intracellular transport \cite{bray2001cell}, where cytoskeletal flows and motor-driven transport are inherently time-varying. This motivates the investigation of the behaviour of colloidal systems in unsteady flows, which can provide new insights into the stochastic thermodynamics of systems far from equilibrium. 

Among the various flow models implemented within the framework of unsteady flow settings \cite{bird1987dynamics, bray2001cell, squires2005microfluidics}, the Burgers' flow \cite{burgers1948mathematical} holds a distinguished place. It is the simplest nonlinear partial differential equation that simultaneously retains the advective nonlinearity and viscous diffusion of the Navier-Stokes equations while remaining exactly solvable via the Hopf-Cole transformation \cite{hopf1950partial, cole1951quasi}. This transformation reduces the nonlinear problem to a linear diffusion equation, from which closed-form velocity fields can be obtained for certain prescribed initial conditions \cite{strauss2007partial}. For the cases with no randomness in applied forces or initial conditions, the resulting flow field is deterministic and time-dependent, governed by the Reynolds number (Re) \cite{whitham2011linear}, which measures the relative strength of inertial steepening to viscous smoothing. For $\textrm{Re} < 1$, the velocity profile spreads diffusively and remains free of discontinuities, whereas for $\textrm{Re} > 1$, sharp gradients can develop, even in the absence of noise and external driving. Such shocks constitute the hallmark of Burgers turbulence, or `burgulence’, when the flow is driven by stochastic forcing or random initial conditions \cite{frisch2002burgulence}. This tunability between smooth and shock-forming dynamics, combined with the exact analytical tractability of its solutions, makes the Burgers' equation a particularly powerful and physically motivated choice for studying how a structured, decaying flow field drives a confined colloidal particle away from equilibrium, a question that has remained largely unexplored relative to the well-studied steady-flow counterparts \cite{sharma2011, vucelja2015extreme, gerloff2018stochastic, pagare2019stochastic, saha2024work}. 

To this end, in this article, we present a systematic study of the stochastic thermodynamics of a single colloid, experiencing force due to a harmonic potential and submerged in a time-varying flow field. The dynamic fluid environment is modelled via an unforced and noise-free Burgers' equation \cite{burgers1948mathematical} with deterministic initial conditions to get a time-evolved velocity profile. The resulting analytical solution for the evolving flow field is then coupled to the stochastic dynamics of the trapped colloidal particle within the framework of the Langevin equation \cite{langevin1908}. The analysis of this system suggests that initial dynamics are dominated by the flow field, while long-time dynamics saturate as per the trap strength. Further, we also determine the corresponding work done and heat exchanged by the trapped particle as it moves stochastically through this flow field. While the work increases monotonically with time, the heat exchanged shows an initial decrease followed by a gradual increment. This study, therefore, provides insights into the interplay between two opposing forces, viz., the flow field, which acts to stretch the particle dynamics, and the harmonic trap, which acts to constrain the dynamics. 

The study presented here is structured as follows: Section \ref{sec:system} introduces the various components involved in the system, followed by the construction of the Langevin equation based model to understand the stochastic dynamics of the particle. Thereafter, Section \ref{sec:MSD} provides an analysis of the mean-squared displacement (MSD), which is used as a metric to track the averaged dynamics of the system under varying physical parameters. Finally, the application of stochastic thermodynamics to this system is carried out in Section \ref{sec:stochastic_thermodynamics}, which enables the computation of the work and heat distributions and subsequent interpretations. Finally, the key outcomes are concluded in Section \ref{sec:conclusion}.

\section{Stochastic dynamics of a particle in Burgers' flow field} 
\label{sec:system} 

Let us consider a single colloidal particle moving stochastically in a time-varying flow field, while also experiencing a linear restoring force. Let the flow field, $u(x,t)$, evolve in space and time via the Burgers' equation, which is a non-linear parabolic partial differential equation given by

\begin{equation}
\label{eq:burgers_equation}
\frac{\partial u}{\partial t} + u \frac{\partial u}{\partial x} = \nu \frac{\partial^2 u}{\partial x^2} .
\end{equation}
Here, $\nu > 0$ is the kinematic viscosity.  The above Burgers' equation, Eq. \eqref{eq:burgers_equation}, can be solved analytically using a non-linear Hopf-Cole transformation  \cite{hopf1950partial, cole1951quasi, whitham2011linear, debnath2012linear, salih2016}, which introduces a scalar function $w(x,t)$ such that the velocity flow field $u(x,t)$ is reduced to 
\begin{equation}
\label{eq:hopf_cole_transformation}
u(x,t) = -2\nu \frac{1}{w(x,t)} \frac{\partial w(x,t)}{\partial x} = -2\nu \frac{\partial}{\partial x} \ln w(x,t).
\end{equation}
Upon substituting this relation into Eq. \eqref{eq:burgers_equation}, the non-linear terms cancel out, and the equation reduces to the linear heat equation, given by
\begin{equation}
\label{eq:reduced_heat_equation}
\frac{\partial w}{\partial t} = \nu \frac{\partial^2 w}{\partial x^2}.
\end{equation}

\begin{figure}
    \centering
    \includegraphics[width=\linewidth]{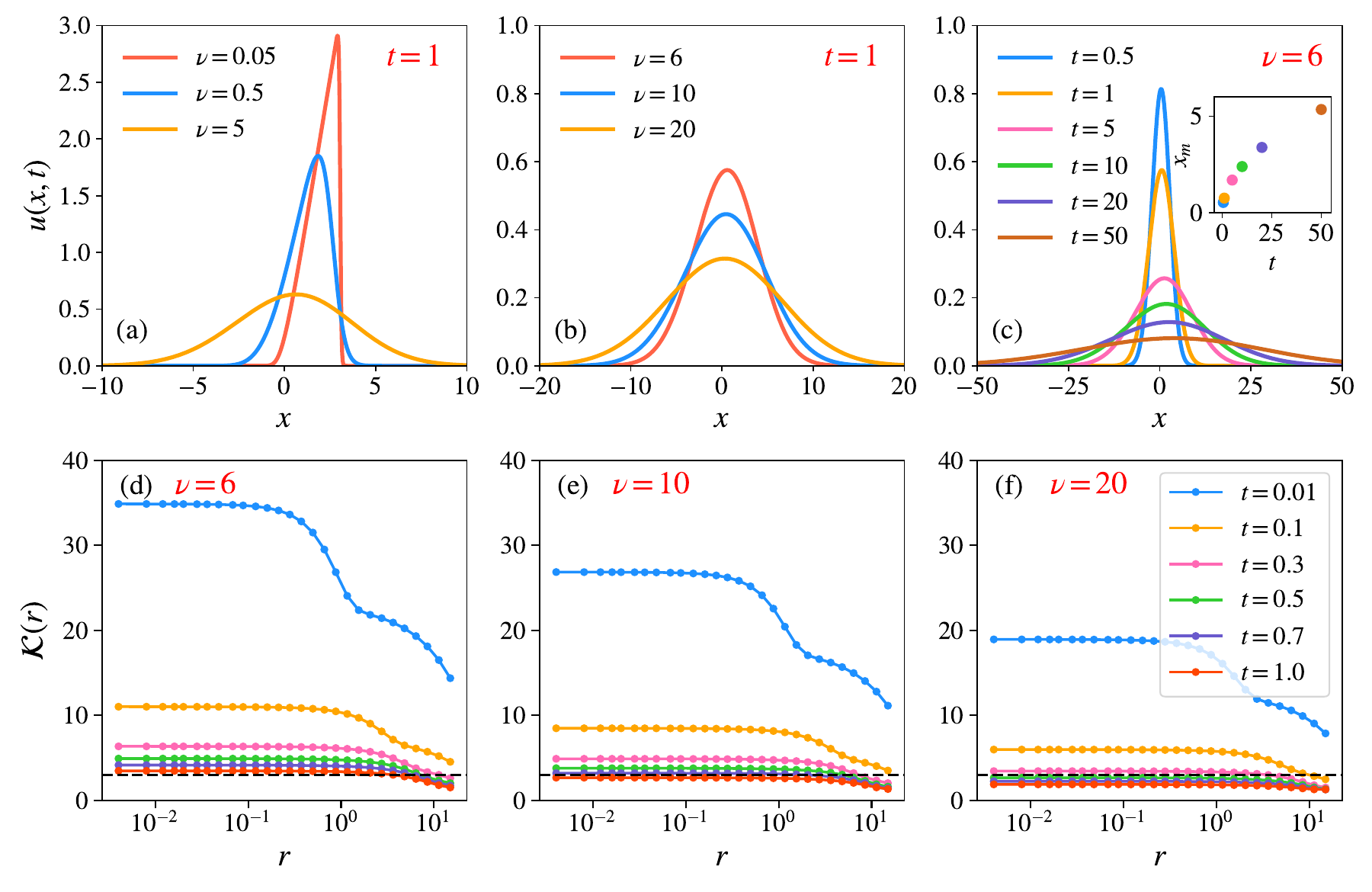}
    \captionsetup{justification=justified, singlelinecheck=false}
    \caption{Spatial profiles of the velocity field $u(x,t)$ obtained from the one-dimensional viscous Burgers equation with a delta initial condition of amplitude $A=5$. (a) Velocity profiles for $\nu=0.05$, $0.5$, and $5$ at $t=1$, illustrating the effect of viscosity on the spatial structure of the flow. (b) Velocity profiles at relatively higher viscosity values, namely $\nu=6$, $10$, and $20$, at the same time instant $t=1$. (c) Time evolution of $u(x,t)$ for $\nu=6$. The inset shows the shift of the flow-field peak along the positive $x$-direction over time. Kurtosis scaling $\mathcal{K}(r)$ of the velocity increments as a function of spatial separation $r$ for (d) $\nu=6$, (e) $\nu=10$, and (f) $\nu=20$. The curves correspond to different time snapshots, with the dashed black horizontal line denoting the Gaussian reference value $\mathcal{K}(r)=3$. Deviations from this reference value indicate non-Gaussian statistics of the velocity increments across spatial scales.}
    \label{fig:flow_field_and_kurtosis}
\end{figure}

This transformation is particularly advantageous because solutions to the linear heat equation are well-characterized. Once the time-evolved solution for $w(x,t)$ is obtained, the velocity field, $u(x,t)$, can be precisely recovered by back-transforming using Eq. \eqref{eq:hopf_cole_transformation}. For systems defined on an infinite spatial domain, solutions to the heat equation are typically found through the application of Fourier transforms and convolution with the heat kernel \cite{strauss2007partial}. For our study, we have employed this to get the time-evolved velocity field for a particular initial condition, viz. a Dirac delta function at the origin. We consider a concentrated point source as the initial condition for the velocity flow field, given by 
\begin{equation}
    u(x,0) = A \, \delta(x).
    \label{eq:delta-condition}
\end{equation}
Here, $\delta(x)$ is the Dirac delta function, and $A$ is the amplitude of the initial flow profile. Using Eq. \eqref{eq:delta-condition} and the Hopf-Cole transformation, the exact closed-form expression for the time-evolved velocity field is given by \cite{whitham2011linear}
\begin{equation}
\label{eq:burgers-flow-delta}
    u(x,t) = \sqrt{\frac{\nu}{\pi t}} \Bigg[ \frac{\Big(e^{\frac{A}{2\nu}}-1\Big)e^{-\frac{x^2}{4\nu t}}}{1 + \frac{1}{2} \Big(e^{\frac{A}{2\nu}}-1\Big)\text{erfc}\Big(\frac{x}{\sqrt{4\nu t}}\Big)} \Bigg],
\end{equation}
where, $\text{erfc}(z) = 1 - \text{erf}(z)$ is the complementary error function. The solution in Eq.~\eqref{eq:burgers-flow-delta} is characterised by the Reynolds number $\mathrm{Re} = A/2\nu$, the ratio of inertial to viscous effects, which measures the competition between nonlinear steepening and viscous smoothing of the velocity profile. The dependence of the flow morphology on $\nu$ is illustrated in Fig.~\ref{fig:flow_field_and_kurtosis}(a) and \ref{fig:flow_field_and_kurtosis}(b): for $\mathrm{Re} > 1$, steep velocity gradients (shocks) develop, whereas for $\mathrm{Re} < 1$ the profile spreads smoothly without discontinuities. Throughout this work we operate in the latter regime. We further note that introducing stochasticity into the initial velocity profile or via random forcing in Burgers' flow gives rise to a turbulent state termed `burgulence'; the deterministic initial condition and absence of random forcing employed here exclude this possibility.

In all time-evolution plots, as shown in Fig. \ref {fig:flow_field_and_kurtosis}(c), the peak of the velocity profile drops and shifts towards positive spatial coordinates as time progresses. The shift has been shown in the inset of Fig. \ref {fig:flow_field_and_kurtosis}(c), where the peak of the flow field has been plotted at different times. This indicates that the velocity of the fastest fluid regions decreases more rapidly over time. Further, Fig. \ref {fig:flow_field_and_kurtosis}(a) shows that the net drift of the peak from the origin is maximum for the fluid with the lowest kinematic viscosity (lowest $\nu$); additionally, its distribution undergoes the least broadening. Moreover, from Burgers' equation (Eq. \ref{eq:burgers_equation}), we infer that $\nu$ serves as the coefficient of the diffusion term, and an increase in $\nu$ is positively correlated with spatial broadening. 

Additionally, in this study, we assume that the interaction of the colloidal particle does not lead to a change in the surrounding flow field. We also restrict the present study to only considering smooth velocity profiles of the fluid. Therefore, to ensure that our colloidal particle does not experience these sharp gradients in the velocity profile, we select parameter regimes where shock formation (or the formation of large gradients) is suppressed. Visual inspection of the profiles for $\nu \in \{6, 10, 20\}$ in Fig. \ref{fig:flow_field_and_kurtosis}(b) shows no macroscopic shocks. In order to ensure the absence of shocks (large gradients) at the mesoscopic scale as well, we evaluate the kurtosis, defined as the standardized fourth moment of the distribution or the field, at different spatial resolutions. For the specific one-dimensional flow field used in this study, the velocity increment across a spatial separation scale $r$ is defined as $\delta_r u = [{u}({x}+{r}) - {u}({x})] $. The scale-dependent kurtosis is then given by
\begin{equation}
\mathcal{K}(r) = \frac{\langle \delta_r u^4 \rangle}{\langle \delta_r u^2 \rangle^2}.
\end{equation}
For smooth Gaussian flow profiles, $\mathcal{K}(r) = 3$ independently of the scale $r$ \cite{mukherjee2023intermittency}. Intuitively, spatial scales $r$ comparable to or smaller than the shock thickness cause strong departures from Gaussianity, where intermittent bursts of extreme velocity gradients give rise to fat tails and result in $\mathcal{K}(r) > 3$. In Fig. \ref{fig:flow_field_and_kurtosis}, we plot the kurtosis $\mathcal{K}(r)$ with $r$ for various viscosity values and time points. As time progresses, $\mathcal{K}(r)$ systematically approaches the expected Gaussian value of $3$ for all viscosity values. Considering a characteristic colloidal particle radius of $a = 0.1$, the kurtosis satisfies $\mathcal{K}(r) \le 3$ at $t \simeq 1$ (see the bright red plots in Figs. \ref{fig:flow_field_and_kurtosis}(d), (e) and (f) for all examined viscosity values at scales comparable to the particle size (\emph{i.e.}, $r \sim a$). This confirms that steep velocity gradients and shock-like structures have effectively dissipated down to the particle scale. Consequently, we allow the fluid velocity field to evolve for a time period of one unit prior to inserting the colloidal particle at the origin. This protocol ensures that the particle experiences a `no-shock' flow field throughout its dynamics.

\subsection{Dynamical Equation for the Colloidal Particle} 
\label{subsec:overdamped_langevin_equation} 
Having introduced the time-dependent flow field, we now look into the dynamics of a colloidal particle in this field. Considering negligible inertial effects, the equation of motion of a tagged colloidal particle of mass $m$ in a viscous medium is given by the overdamped Langevin equation \cite{langevin1908, Lemons1997, balakrishnan2008} 
\begin{equation}
\label{eq:langevin_equation}
m\gamma \frac{dx}{dt} = -\nabla U(x) + \zeta(t),
\end{equation}
where, $\gamma$ is the drag coefficient, $\nabla U$ is the external force, and $\zeta(t)$ is Gaussian white noise with $\langle\zeta(t)\rangle = 0$ and $\langle\zeta(t)\zeta(t')\rangle = 2 m\gamma k_\text{B} T \delta(t-t')$, following the fluctuation-dissipation relation. In terms of the diffusion coefficient $D = k_\text{B} T / m\gamma$ and standardized Gaussian white noise $\eta(t)$, with $\langle\eta(t)\rangle = 0$ and $\langle\eta(t)\eta(t')\rangle = \delta(t-t')$, Eq. \eqref{eq:langevin_equation} reduces to
\begin{equation}
    \frac{dx}{dt} = -\frac{\nabla U(x)}{m\gamma} + \sqrt{2D}\,\eta(t).
\end{equation}

When the medium itself has directed motion, the viscous drag term is modified to $-m\gamma \left( \dot x - u(x,t) \right)$. For a harmonic restoring potential $U(x) = kx^2/2$, the above dynamical equation becomes 
\begin{equation}
\frac{dx}{dt} = u(x,t) - k_{\text{eff}} \, x + \sqrt{2D}\,\eta(t),
\label{eq:langevin}
\end{equation}
where $k_{\text{eff}} = k/m\gamma$. Setting $k=0$ in Eq. \eqref{eq:langevin} leads to dynamics with only the flow field, while setting $u(x,t)=0$ leads to a scenario only influenced by the restoring force. Turning off both leads to an ordinary Brownian motion driven only by thermal noise. Discretizing the above Langevin equation with the Euler-Maruyama scheme \cite{maruyama1955continuous, kloeden1992introduction} leads to 
\begin{equation}
\label{eq:euler-maruyama}
x_{n+1} = x_n + \big[ u(x_n,t_n) - k_{\text{eff}} \, x_n \big] \Delta t + \sqrt{2D\Delta t}\,\eta_n .
\end{equation}

An equivalent description of Eq. \eqref{eq:langevin} in terms of the probability density, $P(x,t)$, of finding the colloidal particle at position $x$ at time $t$ is given by the following Fokker-Planck equation \cite{balakrishnan2008elements}
\begin{equation}
\frac{\partial P(x,t)}{\partial t} = -\frac{\partial}{\partial x} \big[ \left(u(x,t) - k_{\text{eff}} \, x \right) P(x,t) \big] + D \frac{\partial^2 P(x,t)}{\partial x^2},
\label{eq:fpe_unified}
\end{equation}
which we solve numerically using the initial condition $P(x,0) = \delta(x)$ and boundary conditions $P(x\to \pm \infty, t) = 0$. 
\begin{figure}[htbp!]
    \centering
    \includegraphics[width=\linewidth]{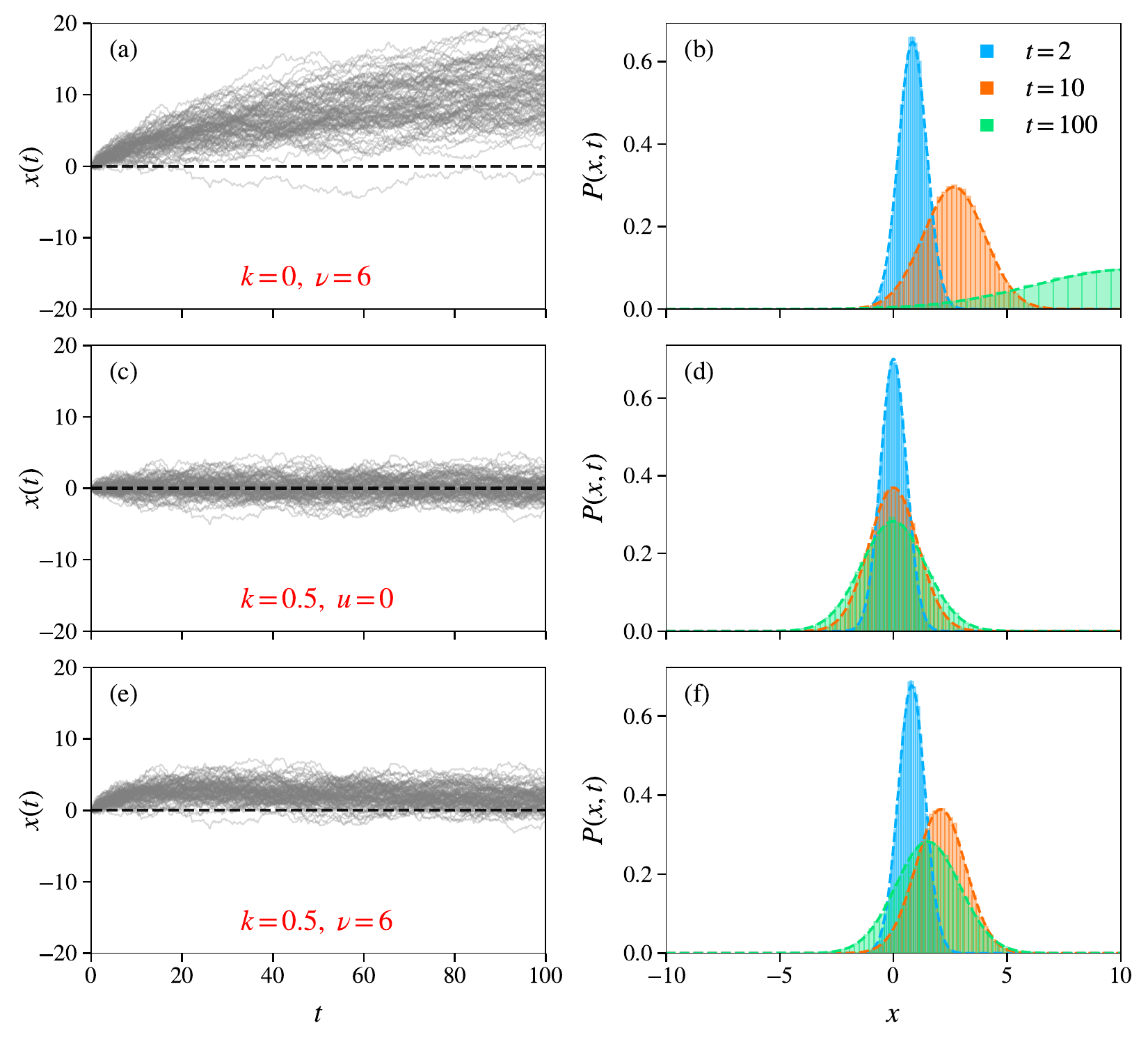}
    \caption{Comparison of stochastic particle trajectories and corresponding Fokker-Planck probability densities for three dynamical configurations. The left column (a, c, e) shows $100$ Langevin trajectories, while the right column (b, d, f) compares position histograms from an ensemble of $10^{5}$ trajectories with the Fokker-Planck solutions at $t=2$, $10$, and $100$. Rows correspond to different force regimes: (a, b) flow-only case ($k=0$, $\nu=6$), illustrating the effect of the flow field on particle transport, (c, d) only the restoring force ($k=0.5$, $u = 0$), showing confinement around the origin, and (e, f) combined case ($k=0.5$, $\nu=6$), demonstrating the interplay between flow-induced transport and restoring forces. Particles are initialized at the origin. The agreement between the position histograms and Fokker-Planck solutions demonstrates the consistency of density function obtained from the simulations with the numerical solution. Simulations use $D=0.088$, $\gamma=2700$, $m=0.0042$, $A=5$ and $\Delta t = 10^{-3}$. The black dashed lines mark $x_0=0$.}
    \label{fig:delta_langevin_fokkerplanck}
\end{figure}

We simulate an ensemble of Langevin trajectories following Eq. \eqref{eq:euler-maruyama} and compare the resulting position distributions with the corresponding empirical distributions obtained by solving the Fokker-Planck equation. Fig. \ref{fig:delta_langevin_fokkerplanck}(a) shows representative trajectories that are driven solely by the flow field and not constrained by any restoring force. These trajectories display a clear directional bias along the velocity field. Conversely, particle dynamics affected by only a restoring force and no flow field are shown in Fig. \ref{fig:delta_langevin_fokkerplanck}(c). As can be seen, this yields symmetric motion centred at the origin. Also, the particles are restricted to move away and keep on diffusing near the periphery of the trap minimum, leading to a steady state at long times. When both restoring force and external flow field are applied, the particle maintains trajectory asymmetry along the flow, but the restoring potential significantly reduces the overall spatial spread, as shown in Fig. \ref{fig:delta_langevin_fokkerplanck}(e). It also demonstrates that, initially the trajectories follow the flow field, as it is relatively stronger than the trap. But over time the flow becomes weak, and the trap becomes the dominant force. As a result the trajectories move back to the well minimum, and an effective drift of the position distribution towards the origin is observed at long times ($t = 100$). Naturally, increasing the restoring-force parameter leads to stronger and faster confinement. In Figs. \ref{fig:delta_langevin_fokkerplanck}(b), (d) and (f), the dashed curves mark the numerical solution obtained using the Fokker-Planck equation. These enclose the histograms obtained from simulated Langevin trajectories, showing good agreement between both approaches. From the plots, we observe that as time progresses, the position density in the case with only the flow field (Fig. \ref{fig:delta_langevin_fokkerplanck}(a)) exhibits the largest drift from the initial state, followed by the case with both the flow and the restoring force. In contrast, when only the restoring force is applied, the density spreads symmetrically around the origin.

\begin{table}[htbp]
\centering
\caption{Parameter selection and derivation guide across kinematic viscosities ($\nu = 6, 10, 20$). Other parameters: $A = 5$, $a = 0.1$, $\rho = 1$, and $k_{\mathrm{B}}T = 1$. }
\label{tab:parameter_selection_guide}
\vspace{0.5em}

\resizebox{\textwidth}{!}{%
\renewcommand{\arraystretch}{1.4}
\begin{tabular}{|c|l|l|l|c|}
\hline
\text{Step} &
\text{Physical Metric} &
\text{Governing Relation} &
\text{Evaluation Formula} &
\text{Calculated Values} \\
\hline

1 & Reynolds number
& $\mathrm{Re} = \frac{A}{2\nu}$
& $\mathrm{Re} = \frac{5}{2\nu}$
& $\{0.417,\, 0.250,\, 0.125\}$ \\[0.4em]

2 & Particle mass
& $m = \frac{4}{3}\pi a^3\rho$
& $m \approx \frac{4}{3}\pi (0.1)^3 (1)$
& $4.19 \times 10^{-3}$ \\[0.4em]

3 & Drag coefficient
& $\gamma = \frac{6\pi\eta a}{m}$ ($\eta = \nu\rho$)
& $\gamma \approx 450\nu$
& $\{2700,\, 4500,\, 9000\}$ \\[0.4em]

4 & Diffusion coefficient
& $D = \frac{k_{\mathrm{B}}T}{m\gamma}$
& $D = \frac{1}{m\gamma}$
& $\{0.08,\, 0.05,\, 0.02\}$ \\[0.4em]

5 & Viscous timescale
& $\tau_v = \gamma^{-1}$
& $\tau_v = \frac{1}{\gamma}$
& $\{3.70,\, 2.22,\, 1.11\} \times 10^{-4}$ \\[0.4em]

6 & Diffusion timescale
& $\tau_D = \frac{L^2}{D}$ ($L \approx a$)
& $\tau_D = \frac{0.01}{D}$
& $\{0.113,\, 0.190,\, 0.378\}$ \\

\hline
\end{tabular}%
}

\label{table: parameter_selection}
\end{table}

As shown above, the particle under only a flow field typically exhibits movement along the direction of the flow, whereas, when it is under only a restoring force, the particle movement is restricted within the trap. The stochastic dynamics of a particle under a restoring force serves as a well-understood benchmark, known as the Ornstein-Uhlenbeck process \cite{uhlenbeck1930, balakrishnan2008elements}. In this study, in particular, the primary goal is to investigate the effects of both these opposing non-equilibrium influences, viz., the constraining effect of a harmonic potential and the unconstrained dynamics coming from a particle in a flow field. The flow field applied here is specifically in the regime where it is non-turbulent and shock-free, while particle dynamics in this fluid is in the overdamped regime. Therefore, the physical parameter values used in the model analysis should also meet these conditions. The strength of the initial flow field is fixed at $A = 5$ throughout the analysis. Based on this, the kinematic viscosity is chosen such that the Reynolds number remains strictly less than unity ($\mathrm{Re} < 1$). Thereafter, the corresponding values for the friction coefficient ($\gamma$), which dictates the velocity relaxation timescale, are obtained via Stokes's law. For the particle dynamics itself, the velocity relaxation time ($\tau_v$) is given by the inverse of the drag coefficient (momentum relaxation time), \emph{i.e.}, $\tau_v=1/\gamma$, while the position relaxation time can be approximated using the diffusion timescale, $\tau_D = L^2/D$. Further, for the validity of the overdamped Langevin equation, we require the diffusion timescale to be significantly larger than the velocity relaxation scale ($\tau_D \gg \tau_v$) \cite{balakrishnan2008elements, vuijk2019anomalous}. Now, setting $k_\text{B} T = 1$ in the Stokes-Einstein relation, one can determine the diffusion timescale $\tau_D$. By comparing the two timescales ($\tau_D$ and $\tau_v$), we establish the physical validity of the overdamped Langevin formulation. Table \ref{table: parameter_selection} summarizes these analyses and the associated parameter selection to ensure internal consistency with our use of the overdamped Langevin equation. In the following sections, we make use of this parameter regime in order to carry out an analysis of the dynamics and thermodynamics of the system under harmonic confinement and in flow.

\section{Mean-squared displacement}
\label{sec:MSD}
Having analyzed the position distribution, one can also compute the mean-squared displacement (MSD) of the particle as it moves in the flow field and experiences a restoring force. MSD gives a measure of the average spread of the trajectories and is defined as
\begin{equation}
    \mathrm{MSD}(t) =  \frac{1}{N} \sum_{i=1}^{N} \big| x_i(t) - x_i(0) \big|^2,
\end{equation}
where $x_i(t)$ denotes the position of the particle in the $i^\text{th}$ trajectory at time $t$, while the average is over a total of $N$ trajectories. Since all simulations start from the origin, the MSD reduces to the second moment of the trajectory distribution $P(x,t)$. 

\begin{figure}[htbp!]
    \centering
    \includegraphics[width=\linewidth]{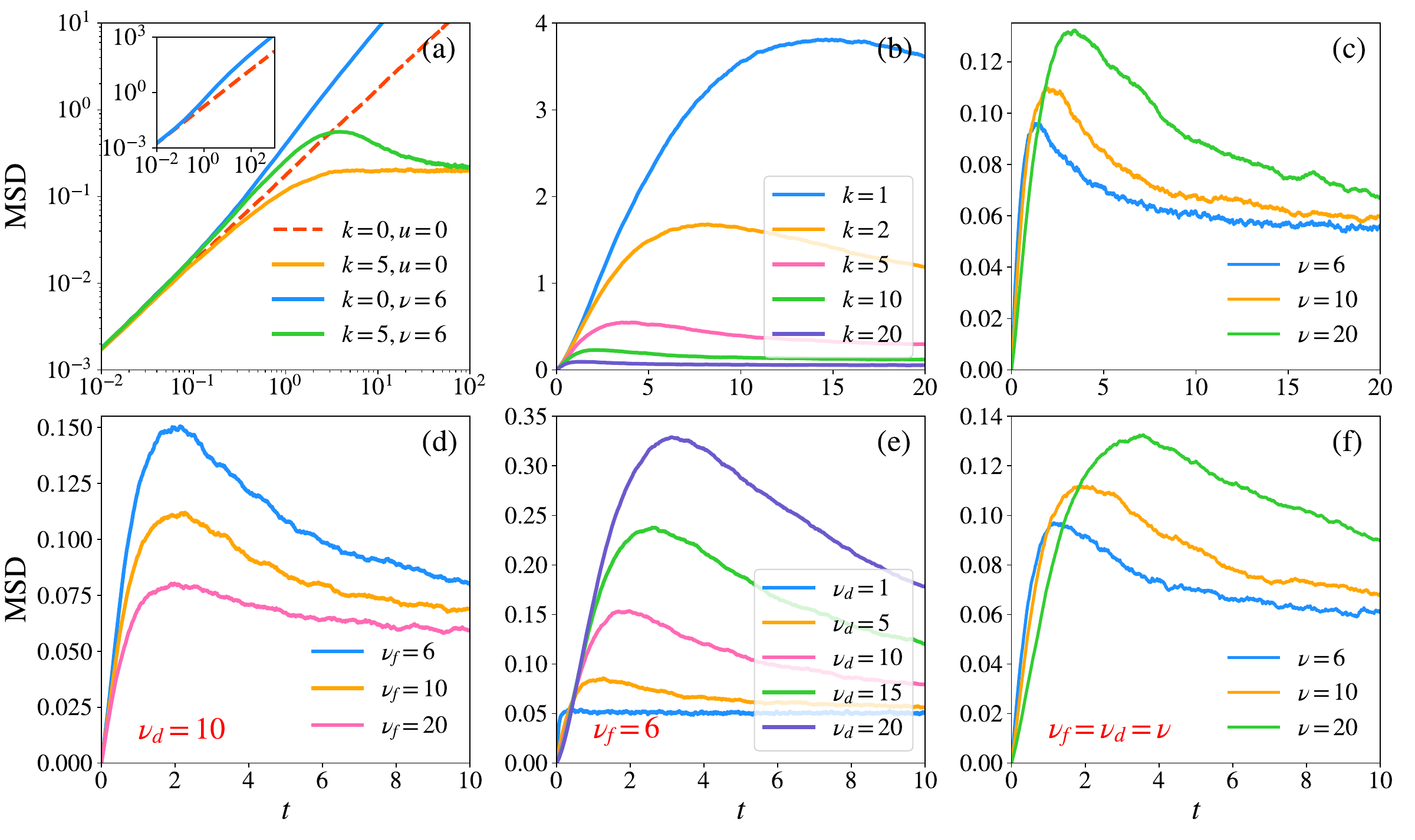}
    \caption{Time evolution of the mean-squared displacement (MSD) across different parameter regimes. (a) Comparison of MSD with and without a flow field for different combinations of $k$ and $\nu$, leading to distinct dynamical properties. (b) MSD for varying trap stiffness ($k = 1,2,5,10,20$), and under flow field ($\nu = 6$). (c) MSD behaviour of the particle experiencing a flow field and restoring force for varying kinematic viscosity ($\nu = 6, 10, 20$) at $k=20$. (d) MSD at varying flow viscosity ($\nu_{f}$) keeping the drag viscous term ($\nu_{d}$) fixed. (e) The same for varying $\nu_{d}$, keeping the drag viscous flow viscosity ($\nu_{f}$) fixed. (f) Considering the third case, where both $\nu_{f}$ and $\nu_{d}$ varies. All simulations were integrated with step size $\Delta t=10^{-3}$ and $A=5$ for all cases. A total of $10^{4}$ trajectories were simulated for the analysis.} 
    \label{fig:msd}
\end{figure}

Fig. \ref{fig:msd}(a) shows the variation of the MSD with time for different cases, \emph{viz.}, i) free diffusion ($k=0$, $u = 0$), ii) diffusion under a restoring trap and no flow ($k=5$, $u = 0$), iii) diffusion in a flow field and no trap ($k=0$, $\nu=6$), and iv) when both the flow field and trap are present ($k=5$, $\nu=6$). The first two cases are standard in the literature; however, we add them in order to compare results with known cases. For free diffusion, MSD is linear, whereas under the trap, the dynamics reach a saturation at long times. When we use only the flow field, the particles tend to have a larger displacement as they are convected away with the surrounding media flow. However, after sufficiently long times, the flow becomes weak, and the dynamics turn into ordinary diffusion, which is represented by an approximately linear growth of MSD as shown in the inset of Fig. \ref{fig:msd}(a). For the case of the combined flow and restoring force, one observes a faster rise in the MSD on the short time scale, followed by a maximum and eventual saturation as the field becomes weak at long times and the trap dominates the dynamics. The MSD varies linearly with time in the short-time limit in all the cases, but at long times, different behaviours emerge due to varying effects of the system and the surroundings.  

At short times, the growth in MSD is linear with time, as expected, since the particles are concentrated near the origin where the restoring force is minimal. The flow does not modify the noise; instead, it adds a deterministic advective drift, which displaces the particle away from the origin and increases the MSD through the mean displacement. As the particles move away from the origin, the restoring force grows and opposes this drift. Since the flow strength decays in time, the restoring force eventually dominates, and in both cases the MSD saturates at the same value. In the presence of the flow field, the competition between advection and the restoring force leads to a transient increase in the MSD before saturation (see the plot for $k=5$, $\nu = 6$ in Fig. \ref{fig:msd}(a)). The time for such a saturation to occur decreases with increasing strength of the restoring force ($k$), as shown in Fig. \ref{fig:msd}(b). 

Finally, in Fig. \ref{fig:msd}(c), we see that higher viscosity ($\nu$) translates to a higher peak in the MSD, which appears to be counter-intuitive. As we have seen from Fig. \ref{fig:flow_field_and_kurtosis}(a) and (b), for higher $\nu$, the field becomes weak at a faster rate. This suggests that, within a given amount of time, a flow field with higher $\nu$ has less convection compared to that for lower $\nu$. Therefore, the resulting displacement of the particle from the initial position should be higher for low $\nu$. The reason behind this is that the effective trap stiffness $k_{\text{eff}} = k/m\gamma$ becomes weak as $\nu$ increases. The particle feels less confinement and can diffuse larger distances for high $\nu$. This results in an increase in the MSD peak for higher $\nu$ values. It should also be noted that the larger $\nu$ slows down the rate of approach to the MSD peak, as the effect of the flow field persists for a longer duration at high $\nu$. However, eventually all MSD curves approach a common saturation value, a phenomenon that occurs as a result of the long-time dynamics being solely controlled by the restoring force, given that the flow field spreads out and decreases in magnitude. 

In the current system, there are multiple parameters that act together to define the system's dynamics. The flow drags the particle away, whereas the harmonic trap tries to confine the particle near its minimum. Also, the kinematic viscosity ($\nu$) appearing in the Burgers' flow affects the friction coefficient of the particle ($\gamma \propto \nu$), which in turn affects diffusion ($D \propto 1/\gamma$). For example, as we have seen in Fig. \ref{fig:msd}(c), the peak of the MSD is higher for high viscosity, which seemed to be counterintuitive, but it happened because the $k_{\text{eff}}$ weakens, which we have discussed in the previous paragraph. To get a deeper insight and a more intuitive understanding, we decouple the friction coefficient ($\gamma$) from the kinematic viscosity ($\nu$) and delineate their individual effects on the dynamics. Let us begin with the overdamped Langevin equation (Eq. \eqref{eq:langevin}). We neglect thermal fluctuations and demonstrate the effects of the deterministic driving forces. The equation of motion for the particle in the noise-free regime then reduces to a linear ordinary differential equation, given by
\begin{equation}
\label{eq:langevin_eq_without_noise}
    \frac{dx}{dt} = u(x,t) - k_{\text{eff}} \, x.
\end{equation}
We next specifically focus on the small Reynolds number regime $\text{Re} = A/2\nu \ll 1$ (high $\nu$), which approximates the Burgers' flow field (Eq. \eqref{eq:burgers-flow-delta}) to a Gaussian, given by
\begin{equation}
\label{eq:gaussian_approx}
    u(x,t) \approx \frac{A}{2\sqrt{\pi \nu_{f}t}} \exp{\left(-\frac{x^2}{4 \nu_{f} t}\right)},
\end{equation}
where, $\nu_{f}$ is the kinematic viscosity of the flow field. For a particle starting at $x(t_0)=0$, the flow field evaluates at $x\approx 0$ in the regime $x\ll \ell_B = \sqrt{4\nu_{f} t}$ throughout the early transient. Therefore, substituting $x=0$ in \eqref{eq:gaussian_approx} gives $u(0,t) = A/(2\sqrt{\pi\,\nu_{f}\,t})$, turning the noise-free deterministic equation of motion of the particle (Eq. \eqref{eq:langevin_eq_without_noise}) into 
\begin{equation}
\label{eq:langevin_eq_without_noise_simplified}
    \frac{dx}{dt} = \frac{A}{2\sqrt{\pi\,\nu_{f}\,t}} - k_{\text{eff}} \, x.
\end{equation}
Solving Eq. \eqref{eq:langevin_eq_without_noise_simplified} gives
\begin{equation}
\label{eq:solution_x}
    x(\xi) = \frac{A}{2\sqrt{\nu_{f} k_{\text{eff}}}} e^{-\xi^2} \textrm{erfi}\left(\xi \right),
\end{equation}
where, $\xi = k_{\text{eff}}\,t$ and $\textrm{erfi}(z)$ is the imaginary error function, represented as $\textrm{erfi}(z) = (2/\pi) \int_{0}^{z} e^{s^{2}} \, ds$.
The expression of $x(\xi)$ contains two dominating components, viz. a growth term in the error function and an exponential decay term. This follows from the initial dynamics of the colloid being dominated by the flow leading to rapid growth and the later dynamics being dominated by the trap, leading to a decay. The expression for $x(\xi)$ therefore has a maximum, which can be obtained by setting $\frac{\text{d}x}{\text{d}\xi}\big|_{\xi_0} = 0$. This leads to a transcendental equation
\begin{equation}
    e^{-\xi_{0}^{2}} \, \text{erfi}(\xi_{0}) = \frac{1}{\sqrt{\pi} \, \xi_{0}},
\end{equation}
with a unique positive root at $\xi_{0} \approx 0.9693$, giving the peak time $t_{0} = \xi_{0}^{2} / k_{\text{eff}} \approx 0.94/k_{\text{eff}}$. The corresponding peak of $x(t)$ is obtained at
\begin{equation}
\label{eq:x_peak}
    x(t_{0}) = \frac{A}{2\sqrt{\nu_{f} \, k_{\text{eff}}}} \frac{1}{\sqrt{\pi} \, \xi_{0}}.
\end{equation} 
At the zero-noise limit ($D=0$), the MSD can be expressed as $\langle x^2(t) \rangle = \langle x(t) \rangle^{2} = x(t)^{2}$, as $x(t)$ is purely deterministic with zero variance. It should, however, be mentioned that $x(t)^{2}$ is the squared displacement, rather than the MSD in the strict sense. However, we will call this quantity the MSD to make it consistent with actual dynamics. Using Eq. \eqref{eq:x_peak}, the MSD in the noise-free regime is then given by 

\begin{equation}
    \langle x^2(t) \rangle \big|_{t_{0}} = \frac{A^{2}}{4 \pi \xi_{0}^{2}} \, \frac{1}{\nu_{f} \, k_{\text{eff}}}.
\end{equation}

We now use the expressions of $t_{0}$ and $\langle x^2(t) \rangle \big|_{t_{0}}$, and pose three experimental scenarios. In the following calculations, we use $k_{\text{eff}} = k/m\gamma_{d} \propto 1/\nu_{d}$, where $\nu_{d}$ is the viscosity that sets the damping, and $\nu_{f}$ is the viscosity that sets the flow field. Additionally, we consider that $\nu_{d}$ and $\nu_{f}$ do not affect each other. 

\textbf{Case a) Varying flow viscosity $\nu_{f}$ at fixed $\nu_{d}$:} When $\nu_{d}$ is fixed, friction coefficient ($\gamma_{d}$) and $k_{\text{eff}}$ remain constant. Therefore, the MSD peaks at a value that is inversely proportional to the flow viscosity, \emph{i.e.}, $\langle x^2(t) \rangle \big|_{t_{0}} \propto 1/\nu_{f}$, at a time $t_{0}$ that is independent of $\nu_{f}$. This implies that the MSD peak becomes lower for higher $\nu_{f}$, but appears at the same time. 

\textbf{Case b) Varying damping $\nu_{d}$ at fixed flow $\nu_{f}$:} Again, using $k_{\text{eff}} \propto 1/\nu_{d}$, leads to $t_{0} = \xi_{0}^{2} / k_{\text{eff}} \propto \nu_{d}$, and $\langle x^2(t) \rangle \big|_{t_{0}} = A^{2}/(4\pi \xi_{0}^{2} \nu_{f} k_{\text{eff}}) \propto \nu_{d}/\nu_{f}$. This shows that increasing $\nu_{d}$ weakens the restoring force (smaller $k_{\text{eff}}$), allowing the particle to drift further before being pulled back. Therefore, both the time to reach the peak and the peak MSD grow linearly with $\nu_{d}$. 

\textbf{Case c) Fully coupled system $\nu_{d} = \nu_{f} = \nu$:} Using $k_{\text{eff}} \propto 1/\nu$, leads to $t_{0} = \xi_{0}^{2} / k_{\text{eff}} \propto \nu$, which confirms the observed linear shift of the peak time with $\nu$. For the MSD peak on the other hand, $\nu_{f}=\nu$ and $k_{\text{eff}} \propto 1/\nu$, resulting in $\langle x^2(t) \rangle \big|_{t_{0}} = A^{2}/(4\pi \xi_{0}^{2} \nu k_{\text{eff}}) = \text{constant}$. The leading-order prediction for MSD therefore states that it is independent of $\nu$, which implies that the MSD peak appears at the same height.

\begin{table}[]
    \centering
    \setlength{\tabcolsep}{10pt}
    \begin{tabular}{cccccc}
        \hline
        Case & Scenario & Fixed & Varies & $t_{0}$ & $\langle x^2(t) \rangle \big|_{t_{0}}$ \\
        \hline
         a) & $\nu_{f}$ increases, $\nu_{d}$ is constant & $\nu_{d}$, $k_{\text{eff}}$ & $\nu_{f}$ & constant & $\frac{1}{\nu_{f}}$ \\
         b) & $\nu_{d}$ increases, $\nu_{f}$ is constant & $\nu_{f}$ & $\nu_{d}$, $k_{\text{eff}}$ & $\propto \nu_{d}$ & $\nu_{d}$ \\
         c) & both coupled, $\nu_{d} = \nu_{f} = \nu$ & -- & $\nu$ & $\nu$ & constant \\
        \hline
    \end{tabular}
    \caption{MSD peaks and corresponding times at three different scenarios with $\nu_{f}$ and $\nu_{d}$.}
    \label{tab:msd_peak_and_time}
\end{table}

The results of these three specialized cases are summarized in Table \ref{tab:msd_peak_and_time}. We also note that this analysis has been carried out while neglecting the effects of thermal noise in order to understand the factors affecting the MSD peak and the corresponding peak time resulting from the leading deterministic forces that drive the dynamics. However, in the reported results in Fig. \ref{fig:msd}, noise has been included as part of the simulation. Fig. \ref{fig:msd}(d) shows the MSD at different values of the flow viscosity $\nu_{f}$, keeping $\nu_{d}$ fixed at 10. For all the cases, the peak appears at nearly the same time, but the peak height decreases as we increase $\nu_{f}$, as demonstrated in case a. As $\nu_{f}$ increases, the flow field has rapid early decay, and because of that, the particle has relatively smaller displacement from the starting position. In contrast, as seen in Fig. \ref{fig:msd}(e), changing $\nu_{d}$ keeping $\nu_{f}$ fixed (case b), leads to the MSD peak as well as the time growing proportionally with $\nu_{d}$, as also mentioned in the table. As $\nu_{d}$ increases, the effective trap stiffness reduces, and the particle can diffuse across larger distances. Finally, the combined effect is shown in Fig. \ref{fig:msd}(f), where we consider $\nu_{d} = \nu_{f} = \nu$. Analytical calculations show that the MSD peaks appear at a later time proportional to $\nu$, keeping the MSD value the same. However, this is not what is represented in Fig. \ref{fig:msd}(f). Although the peak times in the simulation increase proportionally with $\nu$, there is an increase in peak height as well. This disagreement comes primarily from the fact that the Burgers' flow has been approximated at the low Reynolds number limit, which results in a Gaussian solution. The field is further approximated at $x \approx 0$, rendering the time evolution of the flow only at the origin, whereas the simulations employ the complete expression of the flow field (without approximations).

\section{Stochastic Thermodynamics}
\label{sec:stochastic_thermodynamics}

Having understood the dynamics of the particle under the two opposing forces, we now look at the energetics of the system as it executes its motion. Specifically, we compute and analyze the work done and heat exchanged and their corresponding distributions to understand how the trajectory dynamics translate to the energetic exchange and thermodynamics of the system. In this study, we primarily focus on the fluctuations in the thermodynamic variables (work and heat) corresponding to a harmonically trapped colloid in Burgers' flow. Following the formulation of the first law of thermodynamics for a stochastic trajectory \cite{sekimoto1998langevin}, the work done on the system by the external flow protocol \cite{speck2008role}, in this case the flow field while also being trapped in a harmonic potential, in a time interval $t$ along a single trajectory $x(t)$ is given by 
\begin{equation}
W(t) = \int_0^t \vec{v}(\vec{r}, t')\cdot \textbf{$\nabla$} U(r) \, dt'.
\label{eq:work_from_ref}
\end{equation}
Here, $\vec{v}(\vec{r}, t)$ represents the multidimensional velocity of the solvent and $U(r)$ is the applied potential on the particle. For our one-dimensional system with a harmonic potential $U({x}) = k {x}^{2}/2$, and flow field $u(x,t)$, the work done up to a total time $t$ along the trajectory simplifies to 
\begin{equation}
W(t) = k \int_0^t {u}({x,t'}) \, x \, dt'.
\label{eq:work_harmonic}
\end{equation}

The quantity $u(x,t)$ is positive for any $x$ or $t$. Therefore, the accumulated work done can be positive or negative depending on the positional fluctuations around the origin. Apart from thermal noise, there are two forces that drive the system. The flow tries to advect the particle away from the starting position, whereas the harmonic trap confines the dynamics near its minimum. Now, when the surrounding flow injects energy into the system and the particle is driven away from the trap minimum, it gives rise to an instantaneous positive work. On the other hand, occasionally, the particle releases energy to the medium and moves towards the minimum, generating negative work. These instantaneous work values accumulate over time $t$ to give a net positive or negative work. 

The amount of energy exchange between the system and the surrounding bath is represented as the heat production or absorption by the particle, and is given by \cite{speck2008role}
\begin{equation}
    Q(t) = W(t) - \Delta U,
\end{equation}
where $\Delta U$ is the change in the internal energy of the system, given as $\Delta U = U(x(t)) - U(x(0)) = \frac{1}{2} k (x(t)^2-x(0)^2)$. Here, $x(0)$ is the initial position, and $x(t)$ is the position at some later time $t > 0$. Therefore, if the particle starts at the well minimum at the origin, its internal energy is zero, and it increases as it moves away from the minimum. With the trajectory-level definitions of work, heat and internal energy in place, we now look at the distributions and the corresponding first and second moments of these quantities.

\subsection{Trajectory Dynamics and Work Distribution} 

\begin{figure}
    \centering
    \includegraphics[width=\linewidth]{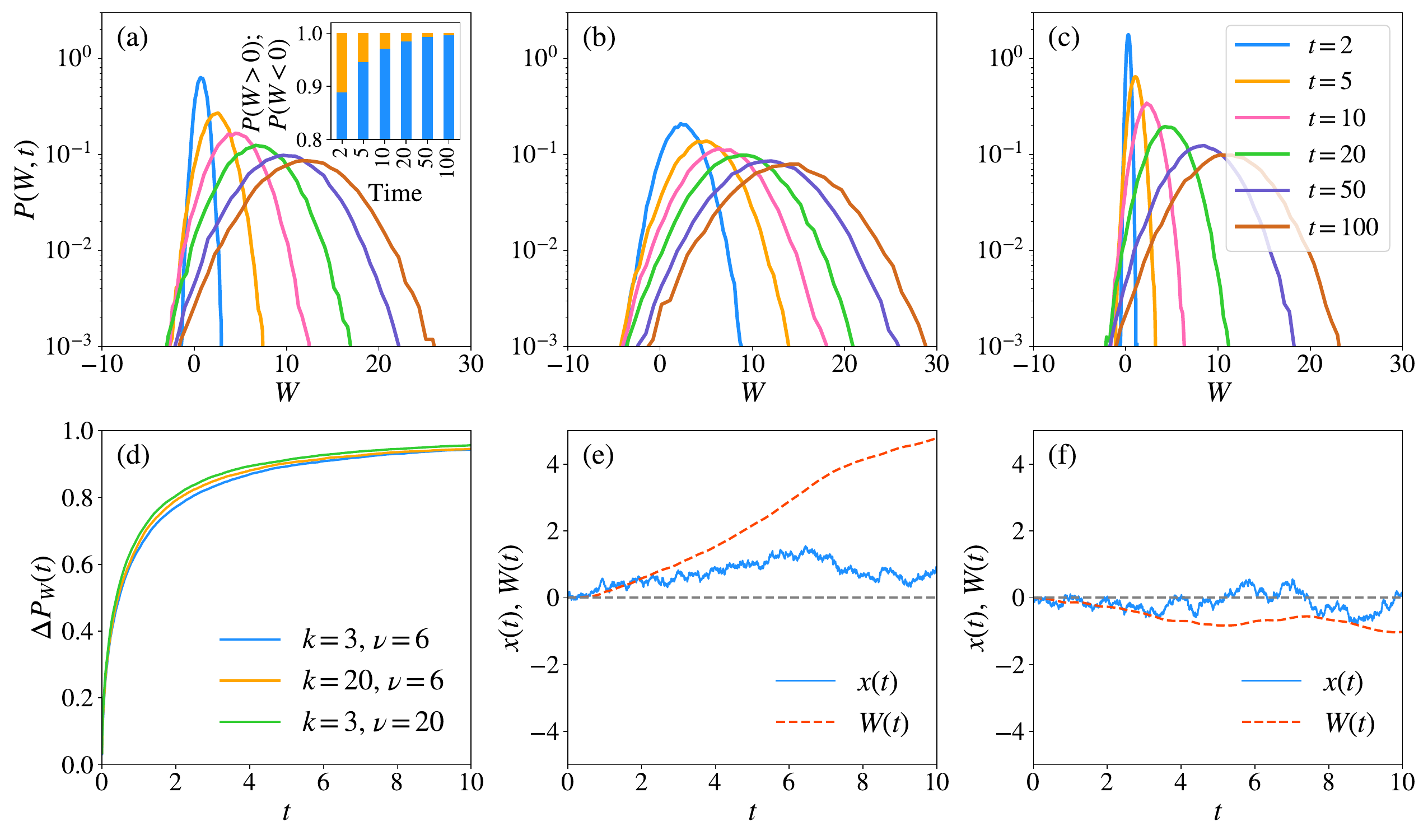}
    \caption{Probability distributions $P(W,t)$ of the stochastic work $W$ under overdamped Langevin dynamics for different combinations of trap stiffness ($k$) and kinematic viscosity ($\nu$): (a) $k=3$, $\nu=6$; (b) $k=20$, $\nu=6$; and (c) $k=3$, $\nu=20$. Distributions at different time instants are shown with different colours. The inset in (a) shows the temporal evolution of the integrated probability fractions for positive work, $P(W>0)$ (blue), and negative work, $P(W<0)$ (orange). (d) Difference between these probability fractions, $\Delta P_W(t)=P(W>0)-P(W<0)$, for the three parameter combinations, characterising the evolving asymmetry between positive and negative work trajectories. (e, f) Representative particle trajectories exhibiting net positive and negative work accumulation, respectively. The particle position $x(t)$ is shown by the solid blue curve and the corresponding accumulated work $W(t)$ by the dashed red curve. The grey dashed line marks $x(t)=W(t)=0$. For (e, f), we set $k=3$ and $\nu=6$. A total of $5\times10^4$ trajectories were simulated with time step $\Delta t=10^{-3}$.}
    \label{fig:sample_work_density_barplot} 
\end{figure}

We begin by looking at the statistics of the work done for the underlying dynamics. In Fig. \ref{fig:sample_work_density_barplot}, we show the time evolution of the work probability density function $P(W, t)$ for different combinations of $k$ and $\nu$. We observe that with time, the distribution peak drops in magnitude, shifts toward more positive $W$ values, and steadily broadens. Figs. \ref{fig:sample_work_density_barplot}(a) and \ref{fig:sample_work_density_barplot}(b) are plotted for the same flow field, but with different stiffness coefficients ($k$). As also evident from Eq. \eqref{eq:work_harmonic}, the system tends to have larger work fluctuations when trapped under a stronger potential. Similarly, for a fixed $k$, the system has narrower work fluctuations for higher values of the viscosity coefficient ($\nu$), which is demonstrated in Fig. \ref{fig:sample_work_density_barplot}(c). This can be understood as follows. When the trap stiffness ($k$) is higher, the system performs more work to hold itself against the flow field and stay near the minimum. On the other hand, when the viscosity coefficient is higher, the flow strength becomes weak more rapidly, and the system performs relatively less work against the surrounding flow, leading to narrower distributions. From the distributions, it is also evident that there exist some trajectories which have negative accumulated work at any given time instant. We, therefore, also compute the number of trajectories having positive and negative accumulated work, and plot the fraction in the inset of Fig. \ref{fig:sample_work_density_barplot}(a). It shows that over time, the number of negative work-generating trajectories (shown in orange) gradually decreases, and at sufficiently long times the probability of such a trajectory becomes negligibly small. However, it never reaches zero, as there will always be some non-zero probability of obtaining negative work. 

In Fig. \ref{fig:sample_work_density_barplot}(d), we show how the number difference between the positive and negative accumulated work, $\Delta P_W(t) = P(W>0) - P(W<0)$, changes over time. We find that for different combinations of ($k$, $\nu$), the difference between positive and negative work probability fractions approaches 1 as time progresses, indicative of the fact that the probability of negative work decreases substantially with time. Fig. \ref{fig:sample_work_density_barplot}(e) and Fig. \ref{fig:sample_work_density_barplot}(f) illustrate representative colloidal trajectories leading to a net accumulation of positive and negative work, respectively. 

To explain these physical observations, we follow a colloid inserted at the origin subject to symmetric thermal kicks, a linear restoring force, and an asymmetric flow field skewed towards the positive $x$-direction with $u > 0$ everywhere, persistently driving the particle toward positive $x$. As the motion of the colloid starts, random environmental kicks make the particle equally likely to move into positive or negative $x$-directions. As displacement grows, the restoring force increases in strength proportionally to position. Following a trajectory in positive $x$-space, the advective flow field aids the particle in moving against the restoring force toward larger positive $x$-coordinates. Eventually, as the restoring force strengthens with distance and correspondingly the effect of flow weakens, the fluid drag can no longer compensate for the trap pull and cannot drive the particle further. Conversely, following a particle displaced into negative $x$-space, both the flow field and the restoring force act together to drive the colloid back toward the origin. The primary factor working against this rightward drift is the sequence of random thermal kicks in the negative $x$-direction. Eventually, as displacement increases, the deterministic restoring force dominates and sweeps the colloid back toward the origin. Reverting to the thermodynamic definition of trajectory work presented in Eq. \eqref{eq:work_harmonic}, an infinitesimal work increment $\mathrm{d}W$ will be negative if and only if the spatial coordinate of the colloid at that instant is negative, as both $k$ and $u(x,t)$ remain strictly positive for all $x$ and $t$. Returning to Figs. \ref{fig:sample_work_density_barplot}(e) and \ref{fig:sample_work_density_barplot}(f), typical trajectories leading to positive and negative work directly reflect this requirement. Trajectories accumulating positive work spend a majority of their duration at positive spatial coordinates, whereas the converse holds for negative work trajectories. 

Visualizing an extreme case of negative work accumulation corresponds to a colloid experiencing persistent, consecutive thermal kicks along the negative $x$-direction. Because experiencing a leftward kick is statistically as probable as experiencing a rightward kick, sustaining a consecutive sequence of leftward kicks becomes increasingly less probable over time. Furthermore, a single thermal kick in the positive direction is immediately amplified by both the background flow field and the restoring force. This microscopic competition explains the initial expansion in the range of negative work values (see the broadening in the negative $W$ direction for $P(W,t)$ in Figs. \ref{fig:sample_work_density_barplot}(a) and \ref{fig:sample_work_density_barplot}(c)) when restoring forces can still be compensated, followed by its eventual contraction as the strength of the restoring force increases. A simple analogy is to consider 100 initialized colloidal particles, where roughly 50 particles have a chance of moving rightward and 50 moving leftward. Over time, particles moving rightward are aided by the flow field, leading to an increased rate of positive work accumulation, whereas those moving leftward are opposed by the flow field, leading to a decreased rate of negative work accumulation. Consequently, the density functions are asymmetric about the origin, demonstrating that large positive work values are substantially more probable than large negative work values of the same magnitude. Over longer time durations this rate of distribution broadening competes with the overall rightward translation of the density function, ultimately decreasing the probability of observing negative work values, in full agreement with the physical intuition outlined above.

\subsubsection*{Impact of kinematic viscosity and the crossover phenomenon} 

\begin{figure}
    \centering
    \includegraphics[width=0.9\linewidth]{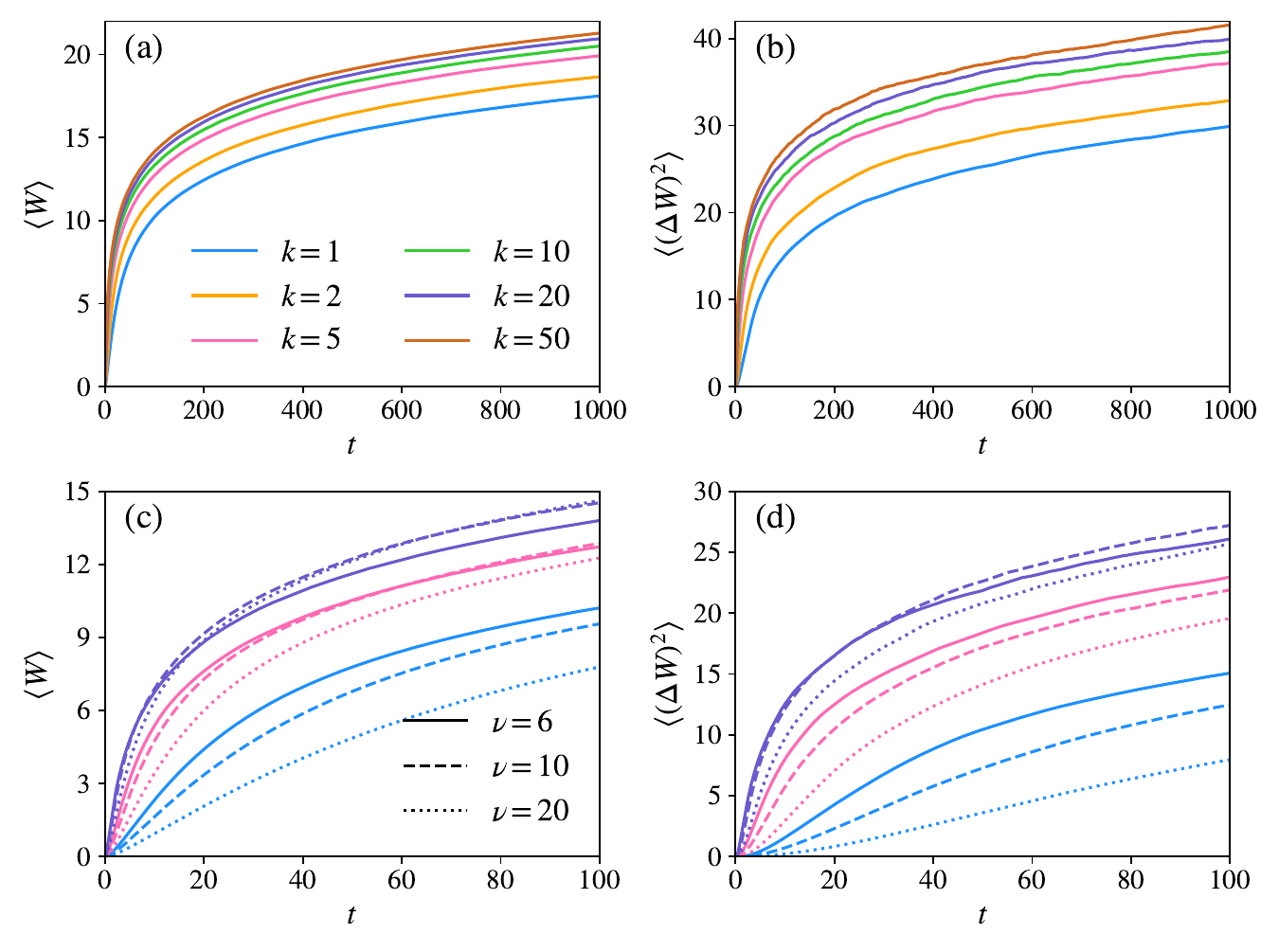}
    \caption{Time evolution of the mean and variance of the stochastic work distribution $P(W,t)$ for different restoring-force parameters $k$ and kinematic viscosities $\nu$. (a, b) Temporal evolution of the mean work and its variance, respectively, for $k = 1, 2, 5, 10, 20, 50$, at fixed baseline parameters $\nu=6$ and $\gamma=2700$. (c, d) Mean work and variance, respectively, for varying viscosity $\nu\in\{6,10,20\}$ and the corresponding drag coefficient $\gamma$, shown for selected values of the trap stiffness $k$. The ordering of the viscosity-dependent curves varies with trap stiffness, giving rise to crossovers in the mean and variance of work. A total of $10^4$ trajectories were simulated with $\Delta t=10^{-3}$ for the analysis.} 
    \label{fig:work_mean_variance} 
\end{figure}

Having analyzed the work distributions, we now look at the competing effects of the kinematic viscosity and the trap stiffness. First, we note that as shown in Figs. \ref{fig:work_mean_variance}(a) and \ref{fig:work_mean_variance}(b), mean work and the corresponding variance increase with time, given that the accumulated positive work done also increases and the distribution broadens (see Fig. \ref{fig:sample_work_density_barplot}). Further, as also shown, increasing the strength of the restoring force ($k$), while keeping the kinematic viscosity ($\nu$) fixed, increases both the mean work done and the corresponding variance. This trend is consistent with the definition of the total work done (Eq. \eqref{eq:work_harmonic}) along a stochastic trajectory. 

Next, we look into the role that viscosity plays in modulating the work done. The solution of the Burgers' equation, Eq. \eqref{eq:burgers-flow-delta}, shows that the velocity flow field has a direct dependence on the kinematic viscosity ($\nu$). Specifically, an increase in the magnitude of $\nu$ leads to an enhanced viscous diffusion of the flow field and causes its peak amplitude to be reduced, while the broader spatial profile and weaker restoring force shorten the temporal window over which the fluid can effectively displace the particle. Concurrently, as outlined in the system framework in Table \ref{table: parameter_selection}, $\nu$ linearly scales with the drag coefficient ($\gamma \propto \nu$), which reduces the effective restoring force $k/m\gamma$. The drag coefficient, in turn, is inversely related to the thermal diffusion coefficient ($D \propto 1 / \gamma$); therefore, an increase in $\gamma$ weakens the strength of random noise kicks. 

These effects can be seen directly in the discretized Langevin equation,
\begin{equation}
    \Delta x = \left[ u(x,t) - \frac{k}{m\gamma}\, x \right] \Delta t + \sqrt{2 D \Delta t}\; \eta(t),
\end{equation}
where $\nu$ enters each of the three terms. Low viscosity gives a stronger initial push but also a faster pull-back toward the trap centre, whereas high viscosity gives a weaker push that the trap is slow to undo; the dominating effect is guided by $k$.
Looking at the variation of mean work done in Fig. \ref{fig:work_mean_variance}(c) and variance in Fig. \ref{fig:work_mean_variance}(d)  for fixed $k$ (same colour curves) across different $\nu$ values (solid, dashed, dotted curves), we observe that the qualitative behaviour remains consistent. Initially, work accumulates rapidly over time before reaching a state of slow increase. However, the parameter values (both $k$ and $\nu$) affect the magnitude of the mean and variance. Therefore, it is important to understand the interplay between these parameters.

More specifically, in Fig. \ref{fig:work_mean_variance}(c) and  \ref{fig:work_mean_variance}(d), the ordering of the viscosity-dependent curves for mean work and the corresponding variance exhibits a dependence on the trap stiffness $k$ as well. For a lower stiffness ($k = 1$), the lowest viscosity case ($\nu = 6$) consistently yields (up to the time duration examined) higher values than the lower viscosity cases throughout the time frame. Conversely, for a higher stiffness ($k = 5$), a dynamic transition occurs: the $\nu = 6$ curve crosses the $\nu = 10$ curve at $t \approx 60$, resulting in a `crossover' and no unified ordering across viscosity values is observed within the examined time frame for a fixed $k$. In order to make sense of this phenomenon, let us follow the representative cases of $k=1$, where no crossovers happen (up to $t = 100$), and $k=20$, where crossovers occur at $t \approx 10, 20, 70$ units in the plotted time frame, shown in Fig. \ref{fig:work_mean_variance}(c). In the weakly trapped limit ($k = 1$), the effective restoring pull $k_\text{eff} = k / m\gamma$ is negligible regardless of viscosity, leaving the particle barely constrained by the trap. Dynamics are governed almost entirely by early noise exploration and flow persistence. At low viscosity ($\nu = 6$), a high thermal diffusion coefficient $D$ provides strong initial kicks while fluid momentum diffuses slowly, carrying the colloid deep into positive $x$-space and driving high work values and therefore higher mean work values. Conversely, at high viscosity ($\nu = 20$), weak noise kicks and rapid flow dissipation prevent significant displacement. Because the weak restoring force cannot pull the $\nu = 6$ particle back, the low-viscosity case retains its lead for a sufficiently long time, maintaining a strict hierarchy with no crossovers within the shown time range. 

Conversely, for $k = 20$, the restoring force becomes comparable to the flow field-induced effects and the curves cross. At early times ($t \leq 10$ units), the system behaves as in the $k=1$ case, with the $\nu = 6$ curve leading in both mean work and variance. As the flow pulse decays, however, the trap begins to dominate. At $\nu = 6$ ($\gamma = 2700$), the restoring rate is large, so particles are drawn back toward $x = 0$, and the work accumulation slows. At $\nu = 20$ ($\gamma = 9000$), the restoring rate is lower by more than a factor of three. Although the flow pulse is also weaker, the trap cannot yet return the particle to the origin, so the colloid retains its flow-induced displacement, continues to accumulate work, and its variance keeps broadening. Consequently, the higher-viscosity curves overtake the lower-viscosity ones, as shown in Figs. \ref{fig:work_mean_variance}(c) and \ref{fig:work_mean_variance}(d).

\subsection{Heat Probability Distributions}

\begin{figure}
    \centering
    \includegraphics[width=0.9\linewidth]{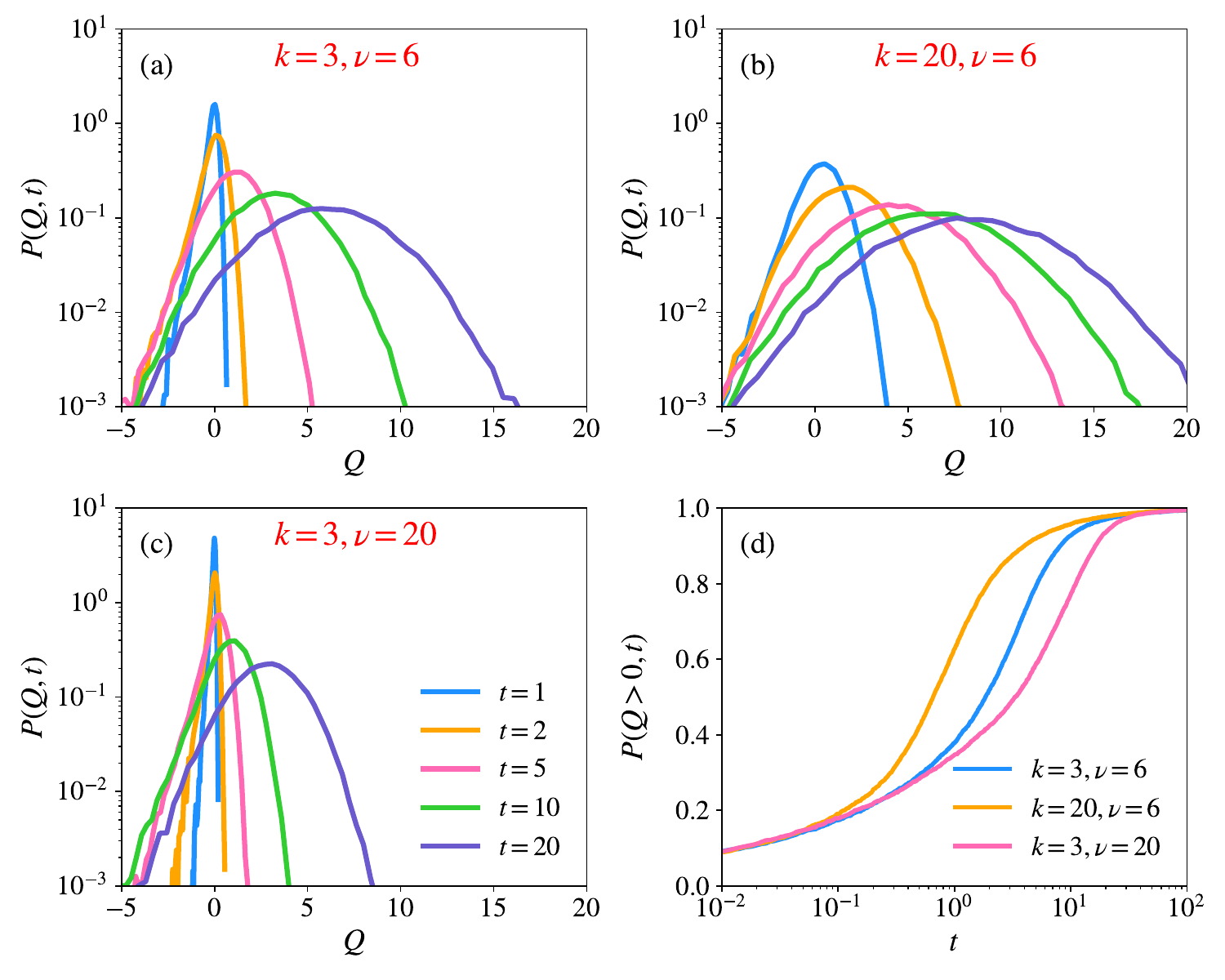}
    \caption{Probability distributions $P(Q,t)$ of the stochastic heat $Q$ under Langevin dynamics for different combinations of trap stiffness $k$ and kinematic viscosity $\nu$: (a) $k=3$, $\nu=6$; (b) $k=20$, $\nu=6$; and (c) $k=3$, $\nu=20$. Distributions at representative time instants ($t=1,2,5,10,20$) are shown in different colours. (d) Temporal evolution of the integrated probability of positive heat, $P(Q>0,t)$, for the three parameter combinations, showing the transition from predominantly negative to predominantly positive heat values. A total of $5\times10^4$ trajectories were simulated with time step $\Delta t=2\times10^{-3}$.}
    \label{fig:heat_sample_density_barplot} 
\end{figure}

Now, let us discuss the heat exchange with the surrounding bath, its temporal evolution and the underlying effects of the restoring force and flow field. In Fig. \ref{fig:heat_sample_density_barplot}, we plot the time evolution of the heat probability density function, $P(Q,t)$, for different combinations of the $(k, \nu)$ pairs. A common feature in these heat-density plots is that, initially, these distributions are weighted towards negative heat, show net drift toward positive values, while the peak height decreases and the distribution broadens with time. Comparing Figs. \ref{fig:heat_sample_density_barplot}(a) and \ref{fig:heat_sample_density_barplot}(b), in which we vary $k$ for the same viscosity value ($\nu = 6$), we see that with an increase in $k$, the peak amplitude drops, the range of accessible $Q$ values increases, and the peak moves toward more positive $Q$. Conversely, when comparing Figs. \ref{fig:heat_sample_density_barplot}(a) and \ref{fig:heat_sample_density_barplot}(c), where we fix $k = 3$ and vary viscosity, we see that with an increase in $\nu$, the peak amplitude increases, the spatial density narrows, and the peak moves toward less positive values within the same time intervals. This is consistent with the fact that an increase in $k$ leads to more work being done against the trap, making $W$ more positive, while an increase in $\nu$ leads to a lowering of the flow field $u(x,t)$, resulting in a reduced push of the particle by the fluid. 

Fig.~\ref{fig:heat_sample_density_barplot}(d) shows how the probability of positive heat, $P(Q>0)$, changes with time $t$ for the three combinations of $k$ and $\nu$. At the shortest time, $t=0.25$, $P(Q>0)$ is below 0.5 in all three cases. This implies that negative heat is more likely than positive heat at short times, which agrees with the negatively skewed density functions in Figs. \ref{fig:heat_sample_density_barplot}(a), (b) and (c). As $t$ increases, $P(Q>0)$ rises in all the three cases and crosses 0.5 at a time that depends on the parameters, which are shown in Fig. \ref{fig:heat_sample_density_barplot}(d).  For fixed $\nu=6$, the rise of $P(Q>0)$ with $t$ is faster for $k=20$ at short times; the curve climbs early and is already close to 1 by $t = 10$ units. For $k=3$, the rise starts later, as if the curve were shifted along the $t$-axis, but once it starts, the slope is steeper than for $k=20$, such that the $k=3$ curve rises faster at intermediate times and approaches the $k=20$ curve at late times. For fixed $k=3$, the curves for $\nu=6$ and $\nu=20$ are nearly identical at short times (up to $t \approx 0.5$). After that, $P(Q>0)$ rises faster for the smaller viscosity, $\nu=6$, agreeing with the increased push provided by the flow. At long times, the curves for both viscosity values overlap. Beyond $t = 50$, positive heat is the most likely outcome for all later time points. By $t=10$, $P(Q>0)$ is above 0.9 in all cases, and at $t=100$ it is close to 1. Overall, this indicates that with time, the probability of heat consumption (negative heat values) steadily decreases and the system increasingly dissipates heat into the surroundings. 

\begin{figure}[htbp!] 
    \centering 
    \includegraphics[width=0.9\linewidth]{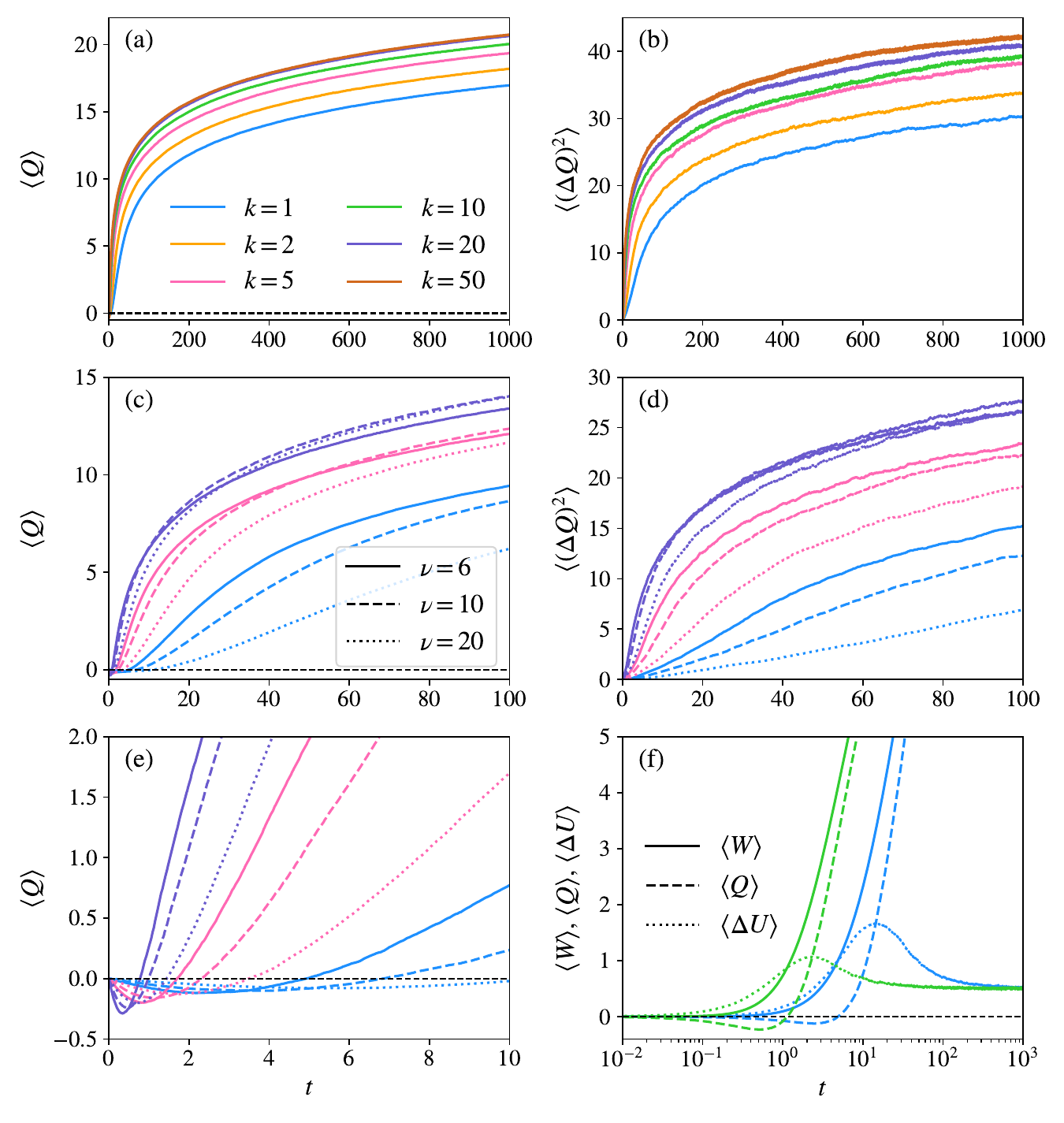}
    \caption{Time evolution of heat statistics (mean and variance) under Langevin dynamics across different restoring force parameters ($k$) and coefficient of viscosity ($\nu$). (a, b) Long-time evolution of the mean heat and its variance, respectively, for different $k \in \{1, 2, 5, 10, 20, 50\}$, at baseline parameters $\nu=6$ and $\gamma=2700$. (c, d) Temporal evolution of the mean heat and variance, respectively, for varying combinations of $k$ and $\nu$, illustrating the viscosity-dependent ordering and crossover behaviour. (e) Short-time behaviour of the mean heat, highlighting its initial transient dip below zero before increasing at later times. (f) Temporal evolution of the mean work $\langle W\rangle$, mean heat $\langle Q\rangle$, and mean change in internal energy $\langle\Delta U\rangle$ for $k=1$ (blue) and $k=10$ (green). A total of $10^4$ trajectories were simulated for the analysis.} 
    \label{fig:heat_mean_varince} 
\end{figure} 

Finally, we analyze the mean heat and the corresponding variance. Figs. \ref{fig:heat_mean_varince}(a) and \ref{fig:heat_mean_varince}(b) show that all curves exhibit a non-linear increasing trend over time. Further, much like mean work, the mean accumulated heat is higher for low viscosity at early times (see Figs. \ref{fig:heat_mean_varince}(b) and \ref{fig:heat_mean_varince}(d)). But, as before, a crossover is seen in the curves for both mean and variance beyond a certain threshold stiffness value (for example, for $k \ge 20$ in the examined time regime here). An interesting deviation from mean work is shown in Fig. \ref{fig:heat_mean_varince}(e), which corresponds to the zoomed-in portions of the mean heat represented in Fig. \ref{fig:heat_mean_varince}(c). In the short-time limit, the mean heat shows a characteristic dip to negative values before eventually becoming monotonically increasing. The rate of approach to this dip and the eventual rise from it is faster for larger $k$ values, leading to a shorter time duration during which the curve crosses the $x$-axis. The initial negative value of mean heat in the short-time limit is indicative of the fact that thermal energy is initially consumed by the system from the surroundings. From the trajectory energy balance $Q(t) = W(t) - \Delta U$, because trajectory work starts at zero ($W(0) = 0$) while random environmental kicks rapidly increase the potential energy ($\Delta U > 0$), the heat must take negative values initially ($\langle Q \rangle < 0$). Eventually, as advective work accumulates over time and $\Delta U$ saturates toward its equilibrium value, the mean heat becomes increasingly positive. The evolution of accumulated work, heat, and internal energy is shown in Fig. \ref{fig:heat_mean_varince}(f). An important point to note is that the internal energy is defined as $\Delta U = k x^{2}/2$; the greater the deviation from the mean, the larger is the internal energy of the system. At short times, the particle is advected away by the flow field, resulting in rapid accumulation of internal energy. However, as the flow field weakens, the particle returns close to the trap minimum, thereby reducing the internal energy. This demonstrates that at early times, the internal energy is defined by both the flow and trap, whereas at longer times, the harmonic trap becomes the sole contributor towards the system's internal energy.

\section{Discussion and Conclusions} 
\label{sec:conclusion} 

In this work, we have examined the stochastic thermodynamics of a single overdamped colloidal particle that is harmonically confined and simultaneously advected by a time-dependent flow field generated from the unforced Burgers' equation. By exploiting the Hopf-Cole transformation, we obtained an analytically tractable, deterministic velocity field for a Dirac-delta initial condition, which allowed us to isolate and systematically study the interplay between advective flow, restoring-force confinement, and thermal noise, without invoking a random or turbulent forcing term in the flow field. We first established a shock-free, overdamped parameter regime by keeping the Reynolds number below unity and using scale-dependent kurtosis to confirm that the flow field is locally Gaussian at the length scale of the colloid, thereby justifying the use of the smooth, deterministic flow field as an external drive rather than a source of additional randomness. Within this regime, the Langevin and Fokker-Planck descriptions were shown to agree closely across all three dynamical configurations considered -- only flow, only restoring force, and the combined case, validating the numerical scheme used throughout the analysis. 

The MSD analysis revealed that the presence of the flow field introduces a qualitatively distinct signature relative to the restoring-force-only case, rather than a monotonic approach to saturation, the combined system exhibits a transient overshoot before relaxing to a common late-time plateau. This behavior is a direct consequence of the flow initially acting against the confining potential before its own viscous decay allows the restoring force to reassert dominance. This analysis highlights how a decaying, non-stationary drive can leave a transient fingerprint on ensemble-averaged observables even after the drive itself has effectively vanished. 

The stochastic work and heat distributions provide a complementary, trajectory-resolved picture of this same competition. Because the sign of the incremental work $\mathrm{d}W$ is set entirely by the instantaneous sign of the particle's position, the growing asymmetry of $P(W,t)$ toward positive values is a direct readout of the flow field's increasingly one-sided influence on trajectories that wander into the positive $x$-direction. We showed that this asymmetry can be understood through a simple picture of a rightward-moving sub-population that is reinforced by the flow and a leftward-moving sub-population that is opposed by it, leading to a systematic bias in the extremal and mean work values as the trajectory ensemble evolves. The heat statistics, related to work through the trajectory energy balance $Q(t) = W(t) - \Delta U$, inherit this same asymmetry at late times but show a distinct short-time regime in which the mean heat dips below zero, reflecting the fact that random thermal kicks raise the potential energy of the particle before advective work has had time to accumulate and compensate for it. 

A particularly notable feature of both the work and heat statistics is the viscosity-dependent crossover in their mean and variance at intermediate trap stiffness. We interpreted this as arising from the competition between two viscosity-dependent effects acting in opposite directions. A lower $\nu$ favors stronger thermal kicks and a longer-lived flow pulse, while the associated smaller drag coefficient also produces a comparatively stronger effective restoring rate $k/m\gamma$ that pulls displaced particles back to the origin more efficiently. Depending on the strength of the trap, either mechanism can dominate at a given time, producing the non-monotonic ordering of viscosity curves observed in Figs. \ref{fig:work_mean_variance} and \ref{fig:heat_mean_varince}. 

The present work establishes a clear distinction between the thermodynamic behaviour of a colloid driven by a time-dependent flow and the behaviour reported in earlier studies employing steady flow geometries, such as shear~\cite{gerloff2018stochastic}, elongational~\cite{sharma2011, saha2024work}, linear mixed~\cite{pagare2019stochastic}, and gradient~\cite{vucelja2015extreme} flows. In those settings, the flow acts as a stationary nonequilibrium drive, whereas the Burgers flow considered here is instead intrinsically transient. The velocity field grows, peaks, and decays on a timescale set by the kinematic viscosity $\nu$ and the initial amplitude $A$, injecting a finite impulse of advective work before effectively switching off. This transient character underlies the distinctive thermodynamic signatures identified in the present study. The MSD overshoot and the viscosity-dependent crossover in work and heat statistics are a combination of features not observed in steady-flow stochastic thermodynamics. Operating in the smooth, shock-free regime $(\text{Re} < 1)$, the present analysis sidesteps the additional complexity of burgulence \cite{frisch2002burgulence} and shock-induced intermittency \cite{whitham2011linear}, while still capturing how the temporal structure of the flow, rather than merely its spatial profile, fundamentally shapes the stochastic energetics of a harmonically trapped particle. This is of direct relevance to colloidal dynamics in microfluidic channels \cite{squires2005microfluidics}, polymer processing flows \cite{bird1987dynamics}, and active biological media \cite{bray2001cell}. 

Taken together, these results show that even a simple, deterministic, shock-free time-dependent flow field can produce rich stochastic thermodynamic behaviour. Built around the Hopf-Cole solution of the Burgers' equation, this framework offers an analytically controlled route to study unsteady flow effects without resorting to fully numerical fluid dynamics and extending into the shock-forming regime ($\mathrm{Re}>1$) excluded here, to connect this framework with burgulence and intermittency.

\section{Data availability}

The data that support the findings of this study are available within the article.

\bibliographystyle{apsrev4-1}
\bibliography{references}

@article{sharma2012force,
  title={The force distribution function of an oscillator model of polymer stretching at constant velocity},
  author={Sharma, Rati and Cherayil, Binny J},
  journal={Journal of Statistical Mechanics: Theory and Experiment},
  volume={2012},
  number={05},
  pages={P05019},
  year={2012}
}

@article{nikoubashman2013computer,
  title={Computer simulations of colloidal particles under flow in microfluidic channels},
  author={Nikoubashman, Arash and Likos, Christos N and Kahl, Gerhard},
  journal={Soft Matter},
  volume={9},
  number={9},
  pages={2603--2613},
  year={2013},
  publisher={The Royal Society of Chemistry},
  doi={https://doi.org/10.1039/c2sm26727f}
}

@article{isa2009velocity,
  title={Velocity oscillations in microfluidic flows of concentrated colloidal suspensions},
  author={Isa, Lucio and Besseling, Rut and Morozov, Alexander N and Poon, Wilson CK},
  journal={Physical Review Letters},
  volume={102},
  number={5},
  pages={058302},
  year={2009},
  publisher={APS},
  doi={https://doi.org/10.1103/PhysRevLett.102.058302}
}

@article{howard2015inertial,
  title={Inertial and viscoelastic forces on rigid colloids in microfluidic channels},
  author={Howard, Michael P and Panagiotopoulos, Athanassios Z and Nikoubashman, Arash},
  journal={The Journal of Chemical Physics},
  volume={142},
  number={22},
  year={2015},
  publisher={AIP Publishing},
  doi={https://doi.org/10.1063/1.4922323}
}

@article{ashkin1986,
  title={Observation of a single-beam gradient force optical trap for dielectric particles},
  author={Ashkin, Arthur and Dziedzic, James M and Bjorkholm, John E and Chu, Steven},
  journal={Optics Letters},
  volume={11},
  number={5},
  pages={288--290},
  year={1986},
  publisher={Optical Society of America},
  doi={https://doi.org/10.1364/OL.11.000288}
}

@article{semeraro2023,
  title={Work fluctuations for a harmonically confined active Ornstein-Uhlenbeck particle},
  author={Semeraro, Massimiliano and Gonnella, Giuseppe and Suma, Antonio and Zamparo, Marco},
  journal={Physical Review Letters},
  volume={131},
  number={15},
  pages={158302},
  year={2023},
  publisher={APS},
  doi={https://doi.org/10.1103/PhysRevLett.131.158302}
}

@article{seifert2012,
  title={Stochastic thermodynamics, fluctuation theorems and molecular machines},
  author={Seifert, Udo},
  journal={Reports on Progress in Physics},
  volume={75},
  number={12},
  pages={126001},
  year={2012},
  publisher={IOP Publishing},
  doi={http://dx.doi.org/10.1088/0034-4885/75/12/126001}
}

@article{vucelja2015extreme,
  title={Extreme-value statistics of work done in stretching a polymer in a gradient flow},
  author={Vucelja, Marija and Turitsyn, Konstantin S and Chertkov, Michael},
  journal={Physical Review E},
  volume={91},
  number={2},
  pages={022123},
  year={2015},
  publisher={APS},
  doi={https://doi.org/10.1103/PhysRevE.91.022123}
}

@article{si2020self,
  title={Self-propelled Janus colloids in shear flow},
  author={Si, Bishwa Ranjan and Patel, Preet and Mangal, Rahul},
  journal={Langmuir},
  volume={36},
  number={40},
  pages={11888--11898},
  year={2020},
  publisher={ACS Publications},
  doi={https://doi.org/10.1021/acs.langmuir.0c01924}
}

@article{pagare2019stochastic,
  title={Stochastic thermodynamics of a harmonically trapped colloid in linear mixed flow},
  author={Pagare, Asawari and Cherayil, Binny J},
  journal={Physical Review E},
  volume={100},
  number={5},
  pages={052124},
  year={2019},
  publisher={APS},
  doi={https://doi.org/10.1103/PhysRevE.100.052124}
}

@article{gerloff2018stochastic,
  title={Stochastic thermodynamics of a confined colloidal suspension under shear flow},
  author={Gerloff, Sascha and Klapp, Sabine HL},
  journal={Physical Review E},
  volume={98},
  number={6},
  pages={062619},
  year={2018},
  publisher={APS},
  doi={https://doi.org/10.1103/PhysRevE.98.062619}
}

@article{saha2024work,
  title={Work distribution of a colloid in an elongational flow field and under Ornstein-Uhlenbeck noise},
  author={Saha, Debasish and Sharma, Rati},
  journal={Physical Review E},
  volume={109},
  number={1},
  pages={014111},
  year={2024},
  publisher={APS},
  doi={https://doi.org/10.1103/PhysRevE.109.014111}
}

@article{salih2016,
  title={Burgers’ equation},
  author={Salih, A},
  journal={Indian Institute of Space Science and Technology, Thiruvananthapuram},
  year={2016}
}

@article{sharma2011,
  title={Work fluctuations in an elastic dumbbell model of polymers in planar elongational flow},
  author={Sharma, Rati and Cherayil, Binny J},
  journal={Physical Review E},
  volume={83},
  number={4},
  pages={041805},
  year={2011},
  publisher={APS},
  doi={https://doi.org/10.1103/PhysRevE.83.041805}
}

@article{langevin1908,
  title={Sur la th{\'e}orie du mouvement brownien}, 
  author={Langevin, Paul},
  journal={Compt. Rendus},
  volume={146},
  pages={530--533},
  year={1908}
}

@article{lemons1997,
  title={Paul Langevin’s 1908 paper “On the Theory of Brownian Motion”[“sur la th{\'e}orie du mouvement brownien,” cr acad. sci.(Paris) 146, 530--533 (1908)]},
  author={Lemons, Don S and Gythiel, Anthony},
  journal={American Journal of Physics},
  volume={65},
  number={11},
  pages={1079--1081},
  year={1997},
  publisher={American Association of Physics Teachers},
  doi={https://doi.org/10.1119/1.18725}
}

@article{wang2005,
  title={Experimental study of the fluctuation theorem in a nonequilibrium steady state},
  author={Wang, GM and Reid, JC and Carberry, DM and Williams, DRM and Sevick, Edith M and Evans, Denis J},
  journal={Physical Review E},
  volume={71},
  number={4},
  pages={046142},
  year={2005},
  publisher={APS},
  doi={https://doi.org/10.1103/PhysRevE.71.046142}
}

@article{uhlenbeck1930,
  title={On the theory of the Brownian motion},
  author={Uhlenbeck, George E and Ornstein, Leonard S},
  journal={Physical Review},
  volume={36},
  number={5},
  pages={823},
  year={1930},
  publisher={APS},
  doi={https://doi.org/10.1103/PhysRev.36.823}
}

@book{balakrishnan2008,
  title={Elements of Nonequilibrium Statistical Mechanics},
  author={Balakrishnan, Venkataraman},
  volume={3},
  year={2008},
  publisher={Springer},
  doi={https://doi.org/10.1007/978-3-030-62233-6}
}

@article{mazonka1999exactly,
  title={Exactly solvable model illustrating far-from-equilibrium predictions},
  author={Mazonka, O and Jarzynski, C},
  journal={arXiv preprint cond-mat/9912121},
  year={1999},
  doi={https://doi.org/10.48550/arXiv.cond-mat/9912121}
}

@article{van2003stationary,
  title={Stationary and transient work-fluctuation theorems for a dragged Brownian particle},
  author={Van Zon, R and Cohen, EGD},
  journal={Physical Review E},
  volume={67},
  number={4},
  pages={046102},
  year={2003},
  publisher={APS},
  doi={https://doi.org/10.1103/PhysRevE.67.046102}
}

@article{farago2002injected,
  title={Injected power fluctuations in Langevin equation},
  author={Farago, Jean},
  journal={Journal of Statistical Physics},
  volume={107},
  number={3},
  pages={781--803},
  year={2002},
  publisher={Springer},
  doi={https://doi.org/10.1023/A:1014538214117}
}

@article{taniguchi2007onsager,
  title={Onsager-Machlup theory for nonequilibrium steady states and fluctuation theorems},
  author={Taniguchi, Tooru and Cohen, EGD},
  journal={Journal of Statistical Physics},
  volume={126},
  number={1},
  pages={1--41},
  year={2007},
  publisher={Springer},
  doi={https://doi.org/10.1007/s10955-006-9252-2}
}

@article{minh2009path,
  title={Path integral analysis of Jarzynski’s equality: Analytical results},
  author={Minh, David DL and Adib, Artur B},
  journal={Physical Review E},
  volume={79},
  number={2},
  pages={021122},
  year={2009},
  publisher={APS},
  doi={https://doi.org/10.1103/PhysRevE.79.021122}
}

@article{trepagnier2004experimental,
  title={Experimental test of Hatano and Sasa's nonequilibrium steady-state equality},
  author={Trepagnier, EH and Jarzynski, Christopher and Ritort, Felix and Crooks, Gavin E and Bustamante, CJ and Liphardt, J},
  journal={Proceedings of the National Academy of Sciences},
  volume={101},
  number={42},
  pages={15038--15041},
  year={2004},
  publisher={National Academy of Sciences},
  doi={https://doi.org/10.1073/pnas.0406405101}
}

@article{wang2002experimental,
  title={Experimental demonstration of violations of the second law of thermodynamics for small systems and short time scales},
  author={Wang, GM and Sevick, Edith M and Mittag, Emil and Searles, Debra J and Evans, Denis J},
  journal={Physical Review Letters},
  volume={89},
  number={5},
  pages={050601},
  year={2002},
  publisher={APS},
  doi={https://doi.org/10.1103/PhysRevLett.89.050601}
}

@article{van2003extension,
  title={Extension of the fluctuation theorem},
  author={Van Zon, Ramses and Cohen, Ezechiel Godert David},
  journal={Physical Review Letters},
  volume={91},
  number={11},
  pages={110601},
  year={2003},
  publisher={APS},
  doi={https://doi.org/10.1103/PhysRevLett.91.110601}
}

@article{saha2009entropy,
  title={Entropy production theorems and some consequences},
  author={Saha, Arnab and Lahiri, Sourabh and Jayannavar, AM},
  journal={Physical Review E},
  volume={80},
  number={1},
  pages={011117},
  year={2009},
  publisher={APS},
  doi={https://doi.org/10.1103/PhysRevE.80.011117}
}

@article{khan2011irreversibility,
  title={Irreversibility-to-reversibility crossover in transient response of an optically trapped particle},
  author={Khan, Manas and Sood, AK},
  journal={Europhysics Letters},
  volume={94},
  number={6},
  pages={60003},
  year={2011},
  doi={https://doi.org/10.1209/0295-5075/94/60003}
}

@article{jimenez2009fluctuation,
  title={Fluctuation relations for a classical harmonic oscillator in an electromagnetic field},
  author={Jim{\'e}nez-Aquino, JI and Velasco, RM and Uribe, FJ},
  journal={Physical Review E},
  volume={79},
  number={6},
  pages={061109},
  year={2009},
  publisher={APS},
  doi={https://doi.org/10.1103/PhysRevE.79.061109}
}

@article{jimenez2010work,
  title={Work-fluctuation theorems for a particle in an electromagnetic field},
  author={Jim{\'e}nez-Aquino, JI and Uribe, FJ and Velasco, RM},
  journal={Journal of Physics A: Mathematical and Theoretical},
  volume={43},
  number={25},
  pages={255001},
  year={2010},
  doi={https://doi.org/10.1088/1751-8113/43/25/255001}
}

@article{jimenez2010entropy,
  title={Entropy production theorem for a charged particle in an electromagnetic field},
  author={Jim{\'e}nez-Aquino, JI},
  journal={Physical Review E},
  volume={82},
  number={5},
  pages={051118},
  year={2010},
  publisher={APS},
  doi={https://doi.org/10.1103/PhysRevE.82.051118}
}

@article{jayannavar2007charged,
  title={Charged particle in a magnetic field: Jarzynski equality},
  author={Jayannavar, Arun Mallojirao and Sahoo, Mamata},
  journal={Physical Review E},
  volume={75},
  number={3},
  pages={032102},
  year={2007},
  publisher={APS},
  doi={https://doi.org/10.1103/PhysRevE.75.032102}
}

@article{saha2008nonequilibrium,
  title={Nonequilibrium work distributions for a trapped Brownian particle in a time-dependent magnetic field},
  author={Saha, Arnab and Jayannavar, AM},
  journal={Physical Review E},
  volume={77},
  number={2},
  pages={022105},
  year={2008},
  publisher={APS},
  doi={https://doi.org/10.1103/PhysRevE.77.022105}
}

@article{carberry2004fluctuations,
  title={Fluctuations and irreversibility: an experimental demonstration of a second-law-like theorem using a colloidal particle held in an optical trap},
  author={Carberry, DM and Reid, James Cowie and Wang, GM and Sevick, Edith M and Searles, Debra J and Evans, Denis J},
  journal={Physical Review Letters},
  volume={92},
  number={14},
  pages={140601},
  year={2004},
  publisher={APS},
  doi={https://doi.org/10.1103/PhysRevLett.92.140601}
}

@article{li2010bending,
  title={Bending dynamics of DNA-linked colloidal particle chains},
  author={Li, Dichuan and Banon, Sam and Biswal, Sibani L},
  journal={Soft Matter},
  volume={6},
  number={17},
  pages={4197--4204},
  year={2010},
  publisher={The Royal Society of Chemistry},
  doi={https://doi.org/10.1039/c0sm00159g}
}

@article{fris2011experimental,
  title={Experimental verification of rapid, sporadic particle motions by direct imaging of glassy colloidal systems},
  author={Fris, J Ariel Rodriguez and Appignanesi, Gustavo A and Weeks, Eric R},
  journal={Physical Review Letters},
  volume={107},
  number={6},
  pages={065704},
  year={2011},
  publisher={APS},
  doi={https://doi.org/10.1103/PhysRevLett.107.065704}
}

@article{lu2013colloidal,
  title={Colloidal particles: crystals, glasses, and gels},
  author={Lu, Peter J and Weitz, David A},
  journal={Annual Review of Condensed Matter Physics},
  volume={4},
  number={1},
  pages={217--233},
  year={2013},
  publisher={Annual Reviews},
  doi={https://doi.org/10.1146/annurev-conmatphys-030212-184213}
}

@article{jop2009experimental,
  title={Experimental study of out-of-equilibrium fluctuations in a colloidal suspension of laponite using optical traps},
  author={Jop, Pierre and Ruben Gomez-Solano, Juan and Petrosyan, Artyom and Ciliberto, Sergio},
  journal={Journal of Statistical Mechanics: Theory and Experiment},
  volume={2009},
  number={04},
  pages={P04012},
  year={2009},
  doi={https://doi.org/10.1088/1742-5468/2009/04/P04012}
}

@article{squires2005microfluidics,
  title={Microfluidics: Fluid physics at the nanoliter scale},
  author={Squires, Todd M and Quake, Stephen R},
  journal={Reviews of Modern Physics},
  volume={77},
  number={3},
  pages={977--1026},
  year={2005},
  publisher={APS},
  doi={https://doi.org/10.1103/RevModPhys.77.977}
}

@book{bray2001cell,
  title={Cell movements: from molecules to motility},
  author={Bray, Dennis},
  year={2001},
  publisher={Garland Science},
  doi={https://doi.org/10.4324/9780203833582}
}

@article{burgers1948mathematical,
  title={A mathematical model illustrating the theory of turbulence},
  author={Burgers, Johannes Martinus},
  journal={Advances in Applied Mechanics},
  volume={1},
  pages={171--199},
  year={1948},
  publisher={Elsevier},
  doi={https://doi.org/10.1016/S0065-2156(08)70100-5}
}

@article{hopf1950partial,
author = {Hopf, Eberhard},
title = {The partial differential equation ut + uux = μxx},
journal = {Communications on Pure and Applied Mathematics},
volume = {3},
number = {3},
pages = {201-230},
doi = {https://doi.org/10.1002/cpa.3160030302},
year = {1950}
}

@article{cole1951quasi,
  title={On a quasi-linear parabolic equation occurring in aerodynamics},
  author={Cole, Julian D},
  journal={Quarterly of Applied Mathematics},
  volume={9},
  number={3},
  pages={225--236},
  year={1951},
  url={https://www.jstor.org/stable/43633894}
}

@article{mukherjee2023intermittency,
  title={Intermittency, fluctuations and maximal chaos in an emergent universal state of active turbulence},
  author={Mukherjee, Siddhartha and Singh, Rahul K and James, Martin and Ray, Samriddhi Sankar},
  journal={Nature Physics},
  volume={19},
  number={6},
  pages={891--897},
  year={2023},
  publisher={Nature Publishing Group UK London},
  doi={https://doi.org/10.1038/s41567-023-01990-z}
}

@incollection{kloeden1992introduction,
  title={Introduction to stochastic time discrete approximation},
  author={Kloeden, Peter E and Platen, Eckhard},
  booktitle={Numerical Solution of Stochastic Differential Equations},
  pages={305--337},
  year={1992},
  publisher={Springer},
  doi={https://doi.org/10.1007/978-3-642-57913-4_3}
}

@article{maruyama1955continuous,
  title={Continuous Markov processes and stochastic equations},
  author={Maruyama, Gisiro},
  journal={Rendiconti del Circolo Matematico di Palermo},
  volume={4},
  number={1},
  pages={48--90},
  year={1955},
  publisher={Springer},
  doi={https://doi.org/10.1007/BF02846028}
}

@book{whitham2011linear,
  title={Linear and nonlinear waves},
  author={Whitham, Gerald Beresford},
  year={2011},
  publisher={John Wiley \& Sons},
  url={https://onlinelibrary.wiley.com/doi/book/10.1002/9781118032954}
}

@book{balakrishnan2008elements,
  title={Elements of Nonequilibrium Statistical Mechanics},
  author={Balakrishnan, Venkataraman},
  volume={3},
  year={2008},
  publisher={Springer},
  doi={https://doi.org/10.1007/978-3-030-62233-6}
}

@incollection{frisch2002burgulence,
  title={Burgulence},
  author={Frisch, Uriel and Bec, J{\'e}r{\'e}mie},
  booktitle={New trends in turbulence Turbulence: nouveaux aspects: 31 July--1 September 2000},
  pages={341--383},
  year={2002},
  publisher={Springer},
  doi={https://doi.org/10.1007/3-540-45674-0_7}
}

@book{strauss2007partial,
  title={Partial differential equations: An introduction},
  author={Strauss, Walter A},
  year={2007},
  publisher={John Wiley \& Sons}
}

@article{vuijk2019anomalous,
  title={Anomalous fluxes in overdamped Brownian dynamics with Lorentz force},
  author={Vuijk, Hidde Derk and Brader, Joseph Michael and Sharma, Abhinav},
  journal={Journal of Statistical Mechanics: Theory and Experiment},
  volume={2019},
  number={6},
  pages={063203},
  year={2019},
  publisher={IOP Publishing and SISSA},
  doi={https://doi.org/10.1088/1742-5468/ab190f}
}

@article{sekimoto1998langevin,
  title={Langevin equation and thermodynamics},
  author={Sekimoto, Ken},
  journal={Progress of Theoretical Physics Supplement},
  volume={130},
  pages={17--27},
  year={1998},
  publisher={Oxford Academic},
  doi={https://doi.org/10.1143/PTPS.130.17}
}

@article{speck2008role,
  title={Role of external flow and frame invariance in stochastic thermodynamics},
  author={Speck, Thomas and Mehl, Jakob and Seifert, Udo},
  journal={Physical Review Letters},
  volume={100},
  number={17},
  pages={178302},
  year={2008},
  publisher={APS},
  doi={https://doi.org/10.1103/PhysRevLett.100.178302}
}

@incollection{debnath2012linear,
  title={Linear partial differential equations},
  author={Debnath, Lokenath},
  booktitle={Nonlinear partial differential equations for scientists and engineers},
  pages={1--147},
  year={2012},
  publisher={Springer},
  doi={https://doi.org/10.1007/978-0-8176-8265-1_1}
}

@book{bird1987dynamics,
  author={Bird, R.B. and Armstrong, R.C. and Hassager, O.},
  title={Dynamics of Polymeric Liquids, Volume 1: Fluid Mechanics, 2nd Edition},
  publisher={John Wiley and Sons Inc.},
  year={1987},
}

@article{blickle2006,
  title = {Thermodynamics of a Colloidal Particle in a Time-Dependent Nonharmonic Potential},
  author = {Blickle, V. and Speck, T. and Helden, L. and Seifert, U. and Bechinger, C.},
  journal = {Physical Review Letters},
  volume = {96},
  issue = {7},
  pages = {070603},
  numpages = {4},
  year = {2006},
  month = {Feb},
  publisher = {American Physical Society},
  doi = {https://doi.org/10.1103/PhysRevLett.96.070603},
}

\end{document}